\documentclass[11pt]{article}
\usepackage[a4paper,left=24mm,right=24mm,top=23mm,bottom=23mm]{geometry}
\usepackage{times}
\usepackage[T1]{fontenc}
\usepackage{amsmath,amssymb,graphicx,booktabs,adjustbox,float,algorithm,algpseudocode,microtype,xcolor,siunitx}
\usepackage[numbers,sort&compress]{natbib}
\usepackage[hidelinks,unicode]{hyperref}
\usepackage{longtable,tabularx}
\graphicspath{{fig/}}
\DeclareSIUnit\angstrom{\text{\AA}}
\newcommand{\msun}{\textsc{msun}}
\newcommand{\sun}{\textsc{sun}}
\newcommand{\eV}{\mathrm{eV}}
\newcommand{\model}{FieldForge}
\newcommand{\E}{\mathbb{E}}
\newcommand{\clip}{\operatorname{clip}}
\newcommand{\wrap}{\operatorname{wrap}}

\newcommand{\ind}[1]{\mathbf{1}\!\left\{#1\right\}}
\newcommand{\papertablesetup}{\centering\small\setlength{\tabcolsep}{3.2pt}}
\newcolumntype{Y}{>{\raggedright\arraybackslash}X}
\newcommand{\dngheader}[1]{%
  #1 & Valid & Unique & Novel & Stable & Metastable & \sun{} & \msun{} &
    $E_{\mathrm{hull}}$ & $E_{\mathrm{form}}$ & RMSD \\
  & (\%)$\uparrow$ & (\%)$\uparrow$ & (\%)$\uparrow$ & (\%)$\uparrow$ & (\%)$\uparrow$ &
    (\%)$\uparrow$ & (\%)$\uparrow$ & (eV/at.)$\downarrow$ & (eV/at.) & (\AA)$\downarrow$ \\}

\hypersetup{pdftitle={FieldForge: A Pretraining and Post-Training Framework for Flow-Based Crystal Generation},pdfauthor={Jiahao Pi, Yijun Li, Shiqian Tan, Caiyuan Ye, Canhui Li, Hanyu Gao, Quansheng Wu, Chenlin Chai}}
\title{FieldForge: A Pretraining and Post-Training Framework for Flow-Based Crystal Generation}
\newcommand{\authoremail}[1]{\href{mailto:#1}{#1}}
\author{%
  Jiahao Pi\textsuperscript{1,2,3}, Yijun Li\textsuperscript{1,2,4},
  Shiqian Tan\textsuperscript{1,2,5}, Caiyuan Ye\textsuperscript{1,2,6,7},\\
  Canhui Li\textsuperscript{1,2,8}, Hanyu Gao\textsuperscript{1,2,9,10},
  Quansheng Wu\textsuperscript{1,2,6,7,*}, Chenlin Chai\textsuperscript{1,2,*}}
\date{}

\makeatletter
\renewcommand{\@maketitle}{%
  \begin{center}
    {\LARGE\@title\par}
    \vspace{0.7em}
    {\large\@author\par}
    \vspace{0.35em}
    \footnotesize
    \textsuperscript{1}FieldQuantum Research Institute, Beijing 100176, China\\
    \textsuperscript{2}FieldQuantum Frontier Research Institute, Beijing 100190, China\\
    \textsuperscript{3}Department of Physics, Tsinghua University, Beijing 100084, China\\
    \textsuperscript{4}Department of Chemical Engineering, Tsinghua University, Beijing 100084, China\\
    \textsuperscript{5}School of Science and Engineering, The Chinese University of Hong Kong (Shenzhen), Shenzhen 518172, China\\
    \textsuperscript{6}Beijing National Laboratory for Condensed Matter Physics and Institute of Physics,\\
    Chinese Academy of Sciences, Beijing 100190, China\\
    \textsuperscript{7}University of Chinese Academy of Sciences, Beijing 100049, China\\
    \textsuperscript{8}School of Intelligence Science and Technology, Peking University, Beijing 100871, China\\
    \textsuperscript{9}Institute of Automation, Chinese Academy of Sciences, Beijing 100190, China\\
    \textsuperscript{10}School of Advanced Interdisciplinary Sciences, University of Chinese Academy of Sciences, Beijing 101408, China\\[0.65em]
    \textsuperscript{*}Correspondence to Quansheng Wu (\authoremail{quansheng.wu@iphy.ac.cn})
    and Chenlin Chai (\authoremail{chaichenlin@fieldquanta.com}).
  \end{center}%
}
\makeatother
\begin{document}
\maketitle
\begin{abstract}
\noindent Generating thermodynamically competitive crystals while retaining novelty remains a central
challenge in materials discovery. To address this challenge, we present \model{}, a flow-based
training framework that unifies pretraining (PT), supervised fine-tuning (SFT), and reinforcement
learning (RL) within a single crystal generator. Pretraining combines a Transformer supporting
variable atom counts with flow matching, while respecting crystal geometry throughout the
generative process. SFT then adapts the pretrained generative distribution through controlled
data selection, preparing the generator for RL without introducing additional training
structures. RL uses a GRPO-inspired critic-free policy update to refine the same velocity field using
stability, novelty, and diversity rewards, with stability estimates provided by an interatomic
potential. On the MP-20 track of LeMat-GenBench, the pretrained \model{} model achieves
state-of-the-art stable-unique-novel (SUN) and metastable-unique-novel (MSUN) rates, combining
thermodynamic quality with uniqueness and novelty.
SFT followed by RL further improves generation performance on both MP-20 and Alex-MP-20,
demonstrating the effectiveness of the complete training framework.
Generated crystals match 55 ICSD-linked Materials Project entries absent from MP-20.
Property calculations identify three candidates with promising mechanical, dielectric,
or electronic transport properties.
\end{abstract}

\section*{Introduction}

Discovering new inorganic materials requires navigating a vast compositional and structural space
to identify crystals that are simultaneously thermodynamically competitive and distinct from known
phases. Deep generative models have emerged as a powerful approach for learning complex
composition--structure distributions \citep{xie2022cdvae,zeni2025mattergen}, while machine-learned
interatomic potentials (MLIPs) enable rapid energetic screening at scale \citep{batzner2022nequip}.
Yet a persistent trade-off limits generative discovery: training a model more extensively on
existing crystal databases improves thermodynamic stability, but often narrows generative coverage
and reduces novelty, constraining the yield of crystals that are simultaneously stable or
metastable, unique, and novel.

Progress in crystal generation has largely focused on pretraining architectures and generative
objectives. Many methods rely on equivariant graph networks to encode Euclidean symmetries under
periodic boundary conditions \citep{xie2022cdvae,jiao2023diffcsp,zeni2025mattergen}, or explicitly
enforce crystallographic symmetry through Wyckoff constraints and asymmetric-unit representations
\citep{jiao2024space,levy2025symmcd}, while recent models adopt Transformer backbones equipped with
periodic geometric biases \citep{joshi2025adit,yi2026crystaldit,hadziveljkovic2026crystalite}. In
parallel, generative formulations have evolved from variational autoencoders with Langevin dynamics
\citep{xie2022cdvae} to joint equivariant diffusion \citep{jiao2023diffcsp}, augmented-space torus
diffusion \citep{cornet2025kldm}, Riemannian and conditional flow matching
\citep{miller2024flowmm,luo2025crystalflow}, and stochastic interpolants
\citep{hollmer2025omatg,albergo2023stochastic}. Despite these advances, standard crystal generators
optimize a single pretraining objective on their training corpus. Even when stability-curated
databases or active-learning pipelines expand the available training data
\citep{schmidt2023alexandria,merchant2023scaling}, pretraining alone does not directly optimize
downstream discovery criteria or decouple thermodynamic quality from novel coverage.

In language and visual generation, aligning pretrained distributions with non-differentiable
objectives relies on staged post-training: supervised fine-tuning (SFT) on curated subsets shapes
the prior distribution \citep{ouyang2022instructgpt,zhang2023instruction,deepseekai2025deepseekr1},
and reinforcement learning (RL) refines the generative policy directly from task-level rewards
\citep{black2024ddpo,fan2023dpok,shao2024deepseekmath,liu2025flowgrpo,xue2025dancegrpo}.
Differentiable trajectory backpropagation \citep{clark2024draft,prabhudesai2024alignprop} does not
directly accommodate crystal discovery, where evaluation depends on structural relaxation,
convex-hull stability, chemical validity, and novelty matching. In CrystalFormer-RL, Cao and Wang fine-tuned a pretrained autoregressive crystal
generator using $-E_{\mathrm{hull}}$ as the stability reward. They estimated crystal energies
with the Orb interatomic potential and evaluated them against the Alexandria convex hull
\citep{cao2026reinforcement}. Other approaches include group-relative policy optimization
(GRPO) for latent diffusion in de novo generation (DNG) \citep{park2025guiding},
stochastic surrogate transitions for flow policies \citep{hollmer2026irl}, and
coverage-aware RL for crystal structure prediction (CSP) \citep{su2026crystalgrpo}.
An open question is how selecting the training examples for SFT before RL affects the
balance between stability and novelty in a direct-space flow model.

\begin{figure}[!htbp]
\centering
\includegraphics[width=\textwidth]{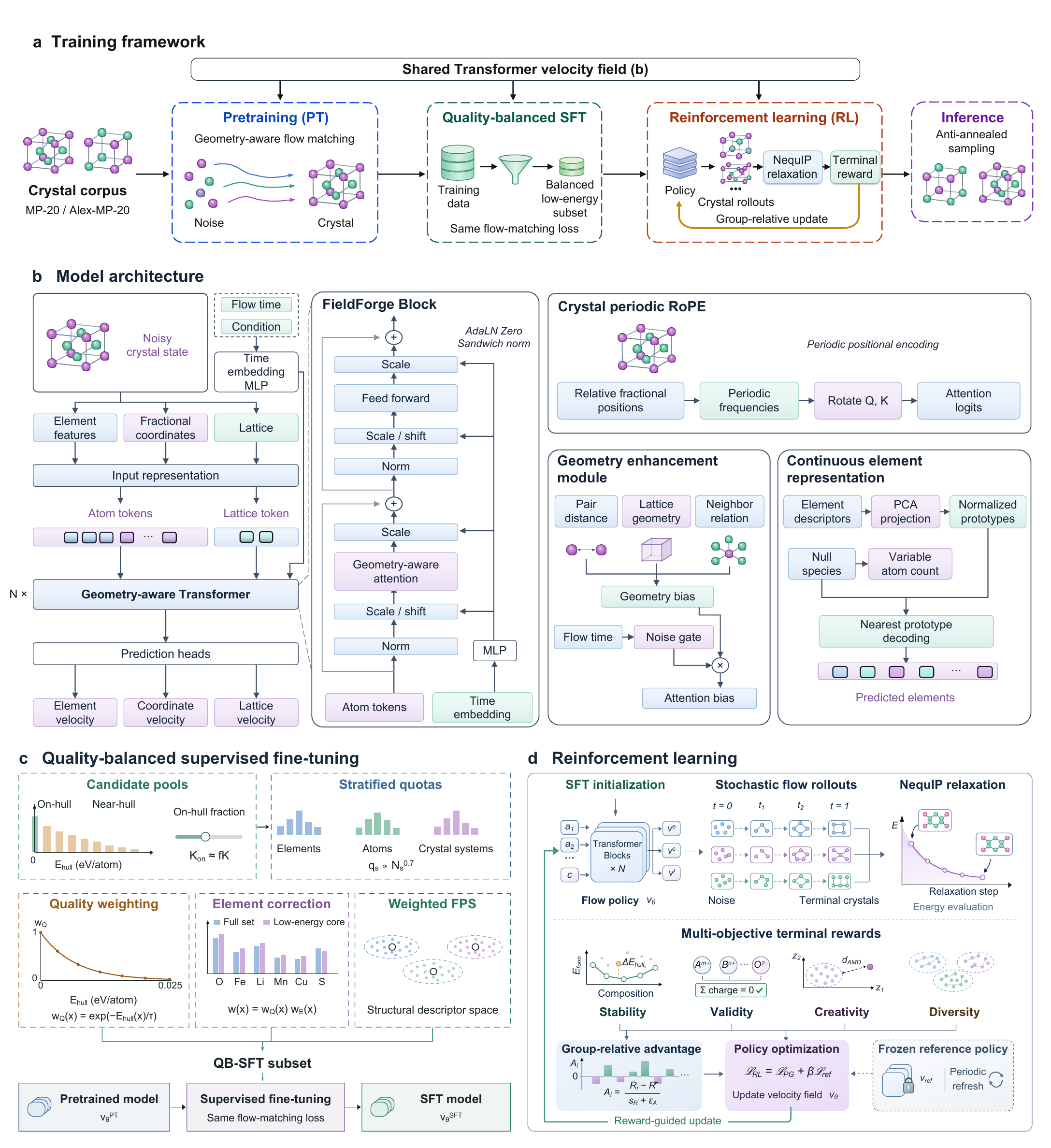}
\caption{Overview of the \model{} framework. \textbf{a}, End-to-end training and inference pipeline
sharing a single Transformer velocity field across pretraining (PT), quality-balanced supervised
fine-tuning (QB-SFT), reinforcement learning (RL), and anti-annealed sampling. \textbf{b}, Model
architecture combining AdaLN-Zero sandwich-norm Transformer blocks, crystal-periodic RoPE, the
geometry enhancement module (GEM), and continuous element representations with a null species for
variable atom counts. \textbf{c}, QB-SFT data-selection pipeline constructing a low-energy,
stratified, and structurally diverse subset without adding new data. \textbf{d}, Critic-free RL
refining the SFT flow policy via stochastic rollouts, NequIP relaxation, multi-objective terminal
rewards, group-relative advantages, and periodic reference regularization.}
\label{fig:arch}
\end{figure}

Here we present \model{}, a unified framework that coordinates pretraining (PT), quality-balanced
supervised fine-tuning (QB-SFT), and critic-free RL within a single Transformer velocity field
(Figure~\ref{fig:arch}). During pretraining, \model{} jointly models element types, periodic
fractional coordinates, and lattice parameters under one rectified-flow objective
\citep{liu2023rectified,lipman2023flow}, encoding crystal geometry through lattice-aware
minimum-image flow paths, crystal-periodic rotary attention, and pairwise geometric biases without
imposing rigid space-group constraints. A learned null-species prototype supports variable atom
counts and broad novel coverage \citep{okhotin2025miad}, establishing a shared foundation that
requires no architectural modification across post-training stages. QB-SFT then continues training
with the same flow-matching loss on a stratified, diversity-preserving subset of the original
training split---introducing neither external structures nor auxiliary models---to adjust the
stable--metastable generation balance through the subset's on-hull fraction and provide an
effective initialization for RL. Finally, RL reuses the pretraining bridge-noise design for
stochastic rollout exploration and updates the same velocity field via critic-free group-relative
advantages \citep{shao2024deepseekmath}, guided by a composite terminal reward combining
MLIP-based stability with chemical validity, novelty, and diversity. At inference, coordinate
anti-annealing \citep{miller2024flowmm} and time-shifted Euler sampling further increase joint
discovery yield without retraining.

Evaluated under the standardized LeMat-GenBench protocol, pretrained \model{} achieves
state-of-the-art stable-unique-novel (\sun{}) and metastable-unique-novel (\msun{}) rates on
MP-20. The complete PT--SFT--RL framework increases combined \sun{}+\msun{} yield on both
MP-20 and Alex-MP-20 and extends the observed stability--novelty frontier on MP-20. The same
flow-based pretraining backbone also delivers competitive performance in composition-conditioned
CSP on MP-20 and MPTS-52, and outperforms reported baselines on the composition-disjoint
MP-20-polymorph-split benchmark. Beyond these benchmarks, \model{} generates structures
matching 55 ICSD-linked Materials Project entries absent from MP-20, including examples of
superconductors, hard materials, negative thermal expansion and magnetism. We also evaluate
the mechanical, dielectric and electronic transport properties of three generated candidates.
Together, these results demonstrate how coordinating
geometry-aware flow pretraining, controlled supervised data selection, reward-based policy
optimization, and inference-time scheduling systematically addresses the stability--novelty
trade-off in materials discovery.

\section{Results}
\label{sec:exp}

\subsection{De novo generation}
\label{sec:dng}

We evaluate de novo generation (DNG) on MP-20 \citep{jain2013materials,xie2022cdvae} and
Alex-MP-20 (derived from Alexandria \citep{schmidt2023alexandria}). For each \model{} training stage, we generate
$2{,}500$ crystals via deterministic Euler sampling, relax them with NequIP
\citep{batzner2022nequip,tan2025nequip}, and score them under LeMat-GenBench
\citep{betala2025lematgenbench}, which evaluates stability with MACE-MP, UMA, and Orb-v3 rather
than NequIP. Crystals with $E_{\mathrm{hull}}\le0$ are classified as stable and those with
$0<E_{\mathrm{hull}}\le0.1\,\eV/\mathrm{atom}$ as metastable; combining each class with
uniqueness and novelty yields \sun{} and \msun{}, respectively.
We compare all four \model{} training stages on both datasets with the same coordinate
anti-annealing strength and time shift ($a=4, s=0$).

On MP-20 (Table~\ref{tab:lemat}), pretrained \model{} outperforms all evaluated baselines in
\sun{}, \msun{}, validity, uniqueness, and RMSD. Adding SFT improves novel coverage and \msun{}
on MP-20, whereas on Alex-MP-20 (Table~\ref{tab:lemat-alex}) it primarily strengthens
thermodynamic quality, lowering $E_{\mathrm{hull}}$ and RMSD while raising \sun{}. Subsequent
RL increases novelty, \sun{} and \msun{} on both datasets. Under the matched sampler,
uniqueness decreases by $0.48$ percentage points on MP-20 and $0.24$ points on Alex-MP-20
but remains above $95\%$ on both. PT-SFT-RL surpasses PT-RL in combined \sun{}+\msun{}
on both benchmarks, and further optimizing the inference sampling parameters ($a, s$) on MP-20
after PT-SFT-RL yields additional gains in joint discovery performance
(Table~\ref{tab:lemat}; Supplementary Section~\ref{app:sampling-optimization}). On Alex-MP-20,
although Chemeleon2 attains a higher \msun{} driven by higher novelty, \model{} (PT-SFT-RL)
delivers substantially higher \sun{} ($5.44\%$ vs.\ $0.20\%$) alongside lower
$E_{\mathrm{hull}}$ and RMSD.

\begin{table}[!htbp]
  \papertablesetup
  \caption{LeMat-GenBench \citep{betala2025lematgenbench} MP-20 results.
  Baseline results are from the leaderboard. $^{*}$ marks models without pre-relaxation.
  The last row reports a fine-sweep result (Supplementary Section~\ref{app:sampling-optimization}).
  $a$ and $s$ denote coordinate anti-annealing and time shift (Section~\ref{sec:method-sampling}).}
  \label{tab:lemat}
  \begin{adjustbox}{max width=\linewidth}
  \begin{tabular}{@{}lcccccccccc@{}}
    \toprule
    \dngheader{Model}
    \midrule
    ADiT$^{*}$ \citep{joshi2025adit} & 90.60 & 87.80 & 26.00 & 0.40 & 36.50 & 0.00 & 1.00 & 0.3333 & $-0.7339$ & 0.3794 \\
    SymmCD$^{*}$ \citep{levy2025symmcd} & 73.40 & 73.00 & 47.00 & 1.40 & 18.60 & 0.10 & 2.40 & 0.8761 & $-0.0195$ & 0.8720 \\
    DiffCSP++$^{*}$ \citep{jiao2024space} & 95.30 & 95.10 & 62.00 & 1.00 & 26.40 & 0.20 & 5.00 & 0.4093 & $-0.5189$ & 0.6933 \\
    MatterGen \citep{zeni2025mattergen} & 95.70 & 95.10 & 70.50 & 2.00 & 33.40 & 0.20 & 15.00 & 0.1834 & $-0.7020$ & 0.3878 \\
    MiAD \citep{okhotin2025miad}        & 96.20 & 94.30 & 40.20 & 6.40 & 62.00 & 1.00 & 16.60 & 0.0804 & $-0.8436$ & 0.2494 \\
    MCFlow \citep{seong2026mcflow}      & 97.20 & 96.30 & 52.20 & 11.90 & 49.30 & 0.70 & 18.90 & 0.0987 & $-0.8513$ & 0.1696 \\
    Chemeleon2$^{*}$ \citep{park2025guiding}  & 95.20 & 88.10 & 71.60 & 0.00 & 39.80 & 0.00 & 21.20 & 0.1557 & $-0.7167$ & 0.4226 \\
    Crystalite \citep{hadziveljkovic2026crystalite} & 97.20 & 95.80 & 53.20 & \textbf{12.70} & 51.60 & 1.50 & 22.60 & 0.0905 & $-0.8916$ & 0.1322 \\
    \midrule
    \multicolumn{11}{@{}l}{\emph{$a=4, s=0$}} \\
    \textbf{\model{} (PT)}        & 97.68 & 96.56 & 59.12 & 11.28 & 57.08 & 3.12 & 29.88 & 0.0809 & $-0.9203$ & \textbf{0.0732} \\
    \textbf{\model{} (PT-RL)}     & 97.20 & 96.60 & 66.88 & 11.04 & 54.44 & \textbf{3.72} & 33.88 & 0.0912 & $-0.9278$ & 0.0994 \\
    \textbf{\model{} (PT-SFT)}    & 97.40 & \textbf{97.20} & 63.56 & 9.00 & 57.00 & 1.88 & 33.96 & 0.0873 & $-0.9074$ & 0.0911 \\
    \textbf{\model{} (PT-SFT-RL)} & 97.68 & 96.72 & \textbf{75.48} & 7.08 & 57.32 & 2.72 & 41.12 & 0.0872 & $-0.8972$ & 0.1087 \\
    \midrule
    \multicolumn{11}{@{}l}{\emph{$a=88, s=4.5$}} \\
    \textbf{\model{} (PT-SFT-RL)} & \textbf{98.32} & 93.96 & 73.68 & 5.80 & \textbf{68.12} & 2.92 & \textbf{46.56} & \textbf{0.0722} & $-1.0120$ & 0.0908 \\
    \bottomrule
  \end{tabular}
  \end{adjustbox}
\end{table}

\begin{table}[!htbp]
  \papertablesetup
  \caption{LeMat-GenBench Alex-MP-20 results. Baseline results are from the leaderboard.
  $^{*}$ marks models without pre-relaxation.}
  \label{tab:lemat-alex}
  \begin{adjustbox}{max width=\linewidth}
  \begin{tabular}{@{}lcccccccccc@{}}
    \toprule
    \dngheader{Model}
    \midrule
    CrystaLLM-$\pi^{*}$ \citep{bone2025crystallmpi} & 93.40 & 93.20 & 23.90 & 4.80 & \textbf{71.30} & 0.30 & 12.50 & 0.0941 & $-0.5811$ & 0.1914 \\
    Chemeleon$^{*}$ \citep{park2025chemeleon}        & 94.00 & 93.90 & 59.80 & 4.00 & 54.40 & 1.00 & 28.00 & 0.1120 & $-0.6344$ & 0.3089 \\
    Chemeleon2$^{*}$ \citep{park2025guiding}
      & 97.40 & 93.50 & \textbf{93.70} & 0.30 & 67.40 & 0.20 & \textbf{62.40} & 0.0959 & $-0.6086$ & 0.2678 \\
    \midrule
    \multicolumn{11}{@{}l}{\emph{$a=4, s=0$}} \\
    \textbf{\model{} (PT)}
      & 95.52 & 95.52 & 67.80 & 6.48 & 63.40 & 2.92 & 42.04 & 0.0755 & $-0.6642$ & 0.0689 \\
    \textbf{\model{} (PT-RL)}
      & \textbf{98.12} & \textbf{96.76} & 74.64 & 4.00 & 71.28 & 1.32 & 52.32 & 0.0688 & $-0.4332$ & 0.0950 \\
    \textbf{\model{} (PT-SFT)}
      & 95.72 & 95.72 & 62.84 & \textbf{11.12} & 67.24 & 4.92 & 42.36 & \textbf{0.0562} & $-0.8447$ & \textbf{0.0538} \\
    \textbf{\model{} (PT-SFT-RL)}
      & 95.76 & 95.48 & 77.40 & 9.48 & 66.44 & \textbf{5.44} & 53.20 & 0.0662 & $-0.5049$ & 0.1010 \\
    \bottomrule
  \end{tabular}
  \end{adjustbox}
\end{table}

\subsection{Crystal structure prediction}
\label{sec:csp}

We evaluate composition-conditioned \model{} models trained without SFT or RL.
We report four-seed means on the full MP-20 and MPTS-52 \citep{jiao2023diffcsp}
test splits using StructureMatcher \citep{ong2013pymatgen} match rate (MR) and normalized RMSE
over matched structures. Across both datasets and sampling budgets, \model{} performs strongly
(Table~\ref{tab:csp-main}): at CSP@1, it achieves the highest MR on MPTS-52 and the lowest RMSE
on MP-20 among compared models, and stays close to the leading baselines at CSP@20. On the
composition-disjoint MP-20-polymorph-split benchmark \citep{martirossyan2025structure},
\model{} trained from scratch on this split achieves the best reported METRe, RMSE and cRMSE among the
compared baselines (Supplementary Section~\ref{app:csp-evaluation}).

\begin{table}[!htbp]
  \papertablesetup
  \caption{CSP results on standard and polymorph-aware splits. MR and METRe are percentages.
  Dashes indicate unreported results. \model{} uses no RL. Supplementary
  Section~\ref{app:csp-evaluation} details the evaluation protocols and baseline sources.}
  \label{tab:csp-main}
  \scriptsize
  \setlength{\tabcolsep}{2pt}
  \begin{tabular*}{\linewidth}{@{\extracolsep{\fill}}l*{11}{c}@{}}
    \toprule
    & \multicolumn{4}{c}{MP-20} & \multicolumn{4}{c}{MPTS-52}
    & \multicolumn{3}{c}{MP-20-polymorph-split} \\
    \cmidrule(lr){2-5}\cmidrule(lr){6-9}\cmidrule(lr){10-12}
    & \multicolumn{2}{c}{CSP@1} & \multicolumn{2}{c}{CSP@20}
    & \multicolumn{2}{c}{CSP@1} & \multicolumn{2}{c}{CSP@20}
    & \multicolumn{3}{c}{One candidate per reference} \\
    \cmidrule(lr){2-3}\cmidrule(lr){4-5}\cmidrule(lr){6-7}\cmidrule(lr){8-9}\cmidrule(lr){10-12}
    Model & MR $\uparrow$ & RMSE $\downarrow$ & MR $\uparrow$ & RMSE $\downarrow$
          & MR $\uparrow$ & RMSE $\downarrow$ & MR $\uparrow$ & RMSE $\downarrow$
          & METRe $\uparrow$ & RMSE $\downarrow$ & cRMSE $\downarrow$ \\
    \midrule
    CDVAE \citep{xie2022cdvae}                      & 33.90 & 0.1045 & --- & --- & 5.34 & 0.2106 & --- & --- & --- & --- & --- \\
    DiffCSP \citep{jiao2023diffcsp}                 & 51.49 & 0.0631 & 77.93 & 0.0492 & 12.19 & 0.1786 & 34.02 & 0.1749 & 53.1 & 0.084 & 0.279 \\
    FlowMM \citep{miller2024flowmm}                 & 61.39 & 0.0566 & --- & --- & 17.54 & 0.1726 & --- & --- & 65.2 & 0.079 & 0.226 \\
    CrystalFlow \citep{luo2025crystalflow}          & 62.02 & 0.0710 & \textbf{78.34} & 0.0577 & 21.00 & 0.1613 & 37.81 & 0.1584 & --- & --- & --- \\
    MCFlow \citep{seong2026mcflow}                  & 64.08 & 0.0561 & 76.08 & 0.0383 & 27.16 & 0.1401 & \textbf{41.45} & 0.1296 & --- & --- & --- \\
    Crystalite \citep{hadziveljkovic2026crystalite} & 66.05 & 0.0329 & 71.94 & \textbf{0.0319} & 31.49 & \textbf{0.0701} & 37.46 & \textbf{0.0794} & --- & --- & --- \\
    OMatG-LinearODE \citep{hollmer2026irl}          & \textbf{69.83} & 0.0741 & --- & --- & 27.38 & 0.1970 & --- & --- & 70.5 & 0.056 & 0.187 \\
    OMatG-IRL \citep{hollmer2026irl}                & 69.09 & 0.0491 & --- & --- & 25.63 & 0.1427 & --- & --- & 70.68 & --- & 0.183 \\
    \midrule
    \textbf{\model{}} & 66.31 & \textbf{0.0322} & 74.68 & 0.0434 & \textbf{31.55} & 0.0991 & 39.61 & 0.0952 & \textbf{75.72} & \textbf{0.0301} & \textbf{0.1442} \\
    \bottomrule
  \end{tabular*}
\end{table}

\subsection{Pretraining trade-offs and inference gains}
\label{sec:frontier}

\begin{figure}[!t]
  \centering
  \includegraphics[width=\linewidth]{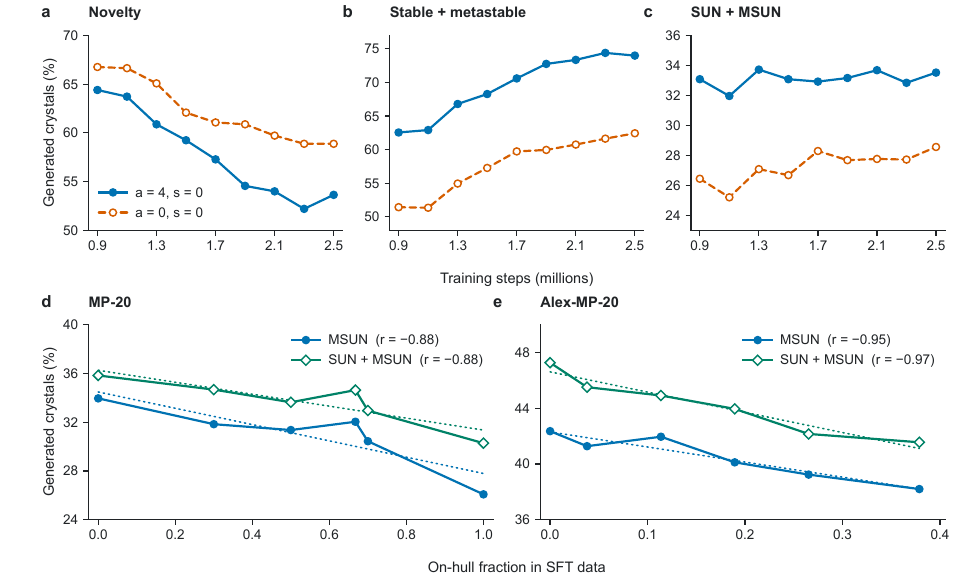}
  \caption{Pretraining trades novelty for stability, whereas coordinate anti-annealing
  and near-hull SFT raise combined discovery yield.
  \textbf{a--c}, Novelty, the fraction of stable or metastable crystals
  ($\mathrm{S}+\mathrm{MS}$) and combined \sun{}+\msun{} yield at nine MP-20 pretraining
  checkpoints. Filled circles denote coordinate anti-annealing ($a=4, s=0$) and open
  circles denote the base sampler ($a=0, s=0$).
  \textbf{d,e}, \msun{} and \sun{}+\msun{} versus the on-hull fraction in SFT subsets of
  5,000 MP-20 structures (\textbf{d}) and 115,000 Alex-MP-20 structures (\textbf{e}),
  both at $T=0.025\,\eV/\mathrm{atom}$. Dotted lines show linear fits and $r$ denotes
  Pearson's correlation coefficient across the six settings per panel
  (Supplementary Table~\ref{tab:sft-ablations}).}
  \label{fig:dng-tradeoff}
  \label{fig:sft-onhull}
\end{figure}

Longer pretraining improves stability at the expense of novelty on MP-20
(Figure~\ref{fig:dng-tradeoff}a--c). With $a=4, s=0$, the fraction of stable or
metastable crystals ($\mathrm{S}+\mathrm{MS}$) rises from $62.56\%$ at $0.9$M steps to
$74.00\%$ at $2.5$M steps, while novelty falls from $64.40\%$ to $53.64\%$. Combined
\sun{}+\msun{} yield stays between $31.96\%$ and $33.72\%$ across all nine checkpoints.

Coordinate anti-annealing increases discovery yield without further training. At every
checkpoint, switching from $a=0, s=0$ to $a=4, s=0$ increases both
$\mathrm{S}+\mathrm{MS}$ and combined yield despite a decrease in novelty.
Supplementary Figure~\ref{fig:ablation-rope} tracks how individual components affect
learning over 18 matched checkpoints. Supplementary Tables~\ref{tab:ablation-lemat}
and~\ref{tab:model-capacity} report the component ablations and model-size comparison
on MP-20.

\subsection{SFT data selection and the stability--coverage balance}
\label{sec:sft-scan}

Through data selection alone---without modifying the model or flow-matching objective---QB-SFT
provides a direct lever to steer the balance between stable and metastable discovery yields
(\sun{} and \msun{}; Figure~\ref{fig:sft-onhull}d,e). Varying the \emph{on-hull fraction} (the
share of SFT structures with $E_{\mathrm{hull}}\approx 0$) shifts this balance: on MP-20,
increasing the on-hull fraction from zero to one raises \sun{} from $1.88\%$ to $4.20\%$, while
reducing combined yield from $35.84\%$ to $30.28\%$. Across both MP-20 and Alex-MP-20, combined
\sun{}+\msun{} peaks at zero on-hull fraction (diverse near-hull selection), whereas excessive
on-hull allocation lowers overall discovery yield---even pulling \sun{} and \msun{} down
together on Alex-MP-20. Selecting a diverse near-hull subset therefore establishes a
controllable, high-yield prior for subsequent RL. Moreover, the same QB-SFT curation transfers
directly to MatterGen \citep{zeni2025mattergen}, improving its combined \sun{}+\msun{} on MP-20
both with and without pre-relaxation (Supplementary Section~\ref{app:sft-cfg-transfer}).

\subsection{RL extends the observed stability--novelty frontier}
\label{sec:rl-what}

\begin{figure}[!htb]
  \centering
  \includegraphics[width=0.84\linewidth]{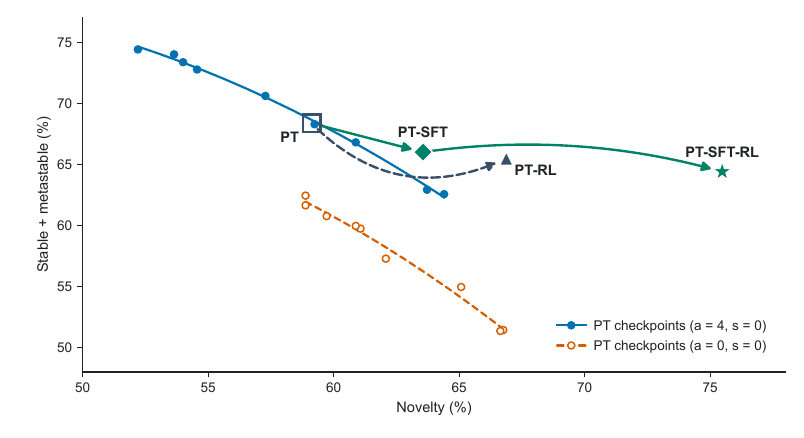}
  \caption{Reinforcement learning extends the observed stability--novelty frontier
  on MP-20, with greater gains in novelty following QB-SFT.
  Circles show the nine pretraining checkpoints in Figure~\ref{fig:dng-tradeoff}a--c
  for each sampler. Solid ($a=4, s=0$) and dashed ($a=0, s=0$) curves are quadratic
  fits over the observed novelty ranges. Solid arrows link PT, PT-SFT and PT-SFT-RL
  in sequence. The dashed arrow links PT directly to PT-RL. The four labelled points
  correspond to the matched results in Table~\ref{tab:lemat} ($a=4, s=0$).}
  \label{fig:rl-nonrl-frontier}
\end{figure}

Under the same deterministic sampler ($a=4, s=0$), RL extends the observed pretraining
stability--novelty frontier (Figure~\ref{fig:rl-nonrl-frontier}). RL substantially increases
novelty with only a minor reduction in the stable-plus-metastable fraction ($\mathrm{S}+\mathrm{MS}$),
driving large gains in combined \sun{}+\msun{} yield (Tables~\ref{tab:lemat}
and~\ref{tab:lemat-alex}). Crucially, starting from the QB-SFT prior (PT-SFT-RL) consistently
outperforms applying RL directly to the pretrained model (PT-RL), achieving the highest novelty
and combined yield among all four training stages. This advantage holds across both MP-20 and
the much larger Alex-MP-20 benchmark, confirming that staged SFT--RL post-training generalizes
reliably across datasets.

\subsection{Discovery of functional crystal materials}
\label{sec:phase-rediscovery}

Crystals generated by \model{} match 55 distinct ICSD-linked entries in the Materials
Project \citep{jain2013materials}. We excluded any pair in which either the generated
structure or the reference matched an entry in MP-20
(Supplementary Section~\ref{app:phase-rediscovery}).
After volume scaling, the median normalized root-mean-square displacement (RMSD) across
the 55 pairs was $0.0021$, with 40 pairs below $0.01$
(Supplementary Table~\ref{tab:phase-rediscovery}).

\begin{figure}[H]
  \centering
  \includegraphics[width=0.94\linewidth]{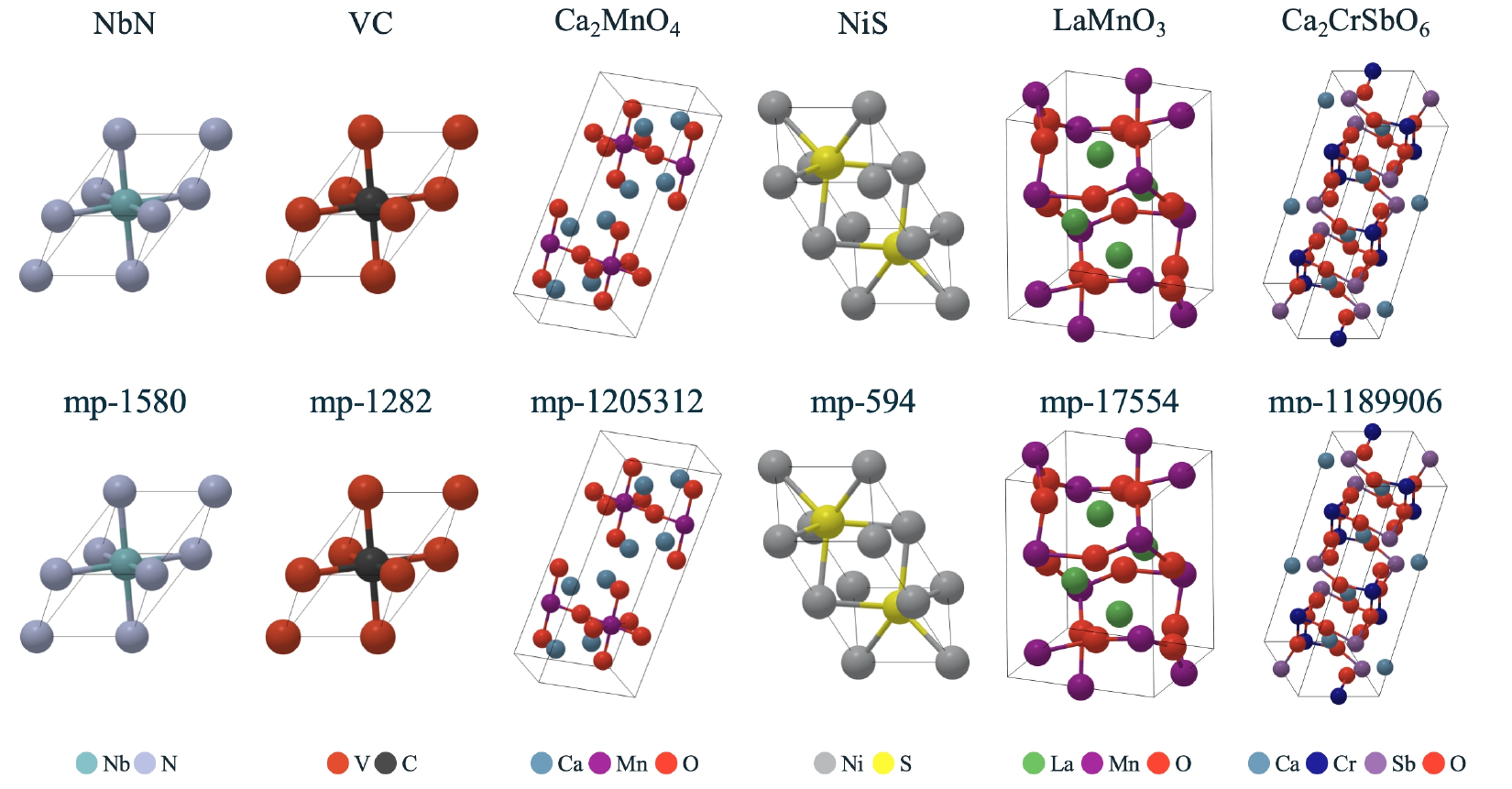}
  \caption{Structural matches outside MP-20. Six representative \model{} structures
  (top) are paired with their ICSD-linked Materials Project references (bottom).
  Each pair is shown in conventional cells with matched orientations and scales.}
  \label{fig:phase-rediscovery}
\end{figure}

Figure~\ref{fig:phase-rediscovery} shows six examples spanning simple binaries and
multicomponent oxides. Among the reference phases, rock-salt $\delta$-NbN exhibits
superconducting transition temperatures up to $16.1\,\mathrm{K}$ in epitaxial films
\citep{chockalingam2008nbn}, and stoichiometric VC has a measured Vickers hardness
of $22.1\pm0.5\,\mathrm{GPa}$ \citep{peng2022vc}. Layered $\mathrm{Ca_2MnO_4}$ exhibits
uniaxial negative thermal expansion of $-21\pm1.8\,\mathrm{ppm\,K^{-1}}$ near its
$I4/mmm$ transition \citep{rocha2020ca2mno4}. Hexagonal NiS undergoes coupled magnetic
and transport transitions near $264\,\mathrm{K}$ \citep{sparks1968nis}.
$\mathrm{LaMnO_3}$ develops A-type antiferromagnetic order below $140\,\mathrm{K}$
\citep{huang1997lamno3} and also exhibits Jahn--Teller orbital ordering
\citep{rodriguez1998lamno3}. $\mathrm{Ca_2CrSbO_6}$ orders ferromagnetically below
$16\,\mathrm{K}$ \citep{retuerto2007ca2crsbo6}.

Beyond rediscovery, we identified three candidates by screening generated \sun{} and
\msun{} structures for functional properties (Supplementary
Section~\ref{app:candidate-properties} and
Table~\ref{tab:candidate-properties}). The calculated elastic moduli of
$\mathrm{Ti_2NbVB_8}$ ($P6/mmm$) yield an estimated Vickers hardness of
$41.23\,\mathrm{GPa}$. For $\mathrm{Ba_4YScTa_2O_{12}}$ ($P4/m$), we predict a static
relative permittivity of $59.58$ and a PBE band gap of $3.044\,\eV$. The estimated
electron mobility of $\mathrm{Zn_3Cd_2Se_5}$ ($R3m$) is $962.69\,\mathrm{cm^2\,V^{-1}\,s^{-1}}$ at
$300\,\mathrm{K}$ and an electron concentration of $10^{17}\,\mathrm{cm^{-3}}$.
LeMat-GenBench places all three candidates within $25\,\mathrm{meV/atom}$ of the convex
hull. HyFF phonon calculations \citep{wang2026hyff} show no pronounced imaginary modes,
although a weak imaginary mode in $\mathrm{Zn_3Cd_2Se_5}$ ($-0.028\,\mathrm{THz}$)
warrants further checks of its dynamical stability.

\section{Discussion}
\label{sec:discussion}

Our results highlight a distinction between thermodynamic quality and discovery yield in
generative crystal design: extending pretraining or curating SFT solely around on-hull phases
improves energetic stability but saturates or lowers combined \sun{}+\msun{} yield, whereas RL
accepts a minor drop in overall stability to expand novelty and drive the largest joint gains.
The benefit of QB-SFT is more pronounced after reinforcement learning than immediately
after fine-tuning, suggesting that the choice of initialization substantially influences the
effectiveness of subsequent policy optimization.
Inference-time scheduling further improves discovery yield without retraining.

The geometry-aware flow formulation used for pretraining extends from de novo generation
to composition-conditioned CSP. When trained from scratch on the polymorph-aware split,
\model{} achieves the highest METRe among the models compared, even though all test
compositions are absent from training (Table~\ref{tab:csp-main}). QB-SFT also transfers
across architectures, improving discovery yield on MP-20 for both \model{} and MatterGen
(Supplementary Section~\ref{app:sft-cfg-transfer}). The \msun{} yield of PT-SFT-RL
varies little across pre-relaxation potentials, and its advantage over PT-SFT persists
under strict compositional filtering (Supplementary
Sections~\ref{app:eval-prerelax} and~\ref{app:composition_audit}).

The 55 ICSD-linked matches outside MP-20 show that \model{} can recover known structures.
The predicted properties of the three functional candidates still require experimental
validation. Large-scale screening relies on MLIP relaxation and hull
estimates, making broader DFT validation and experimental synthesis essential. Moreover,
QB-SFT sensitivity to on-hull allocation varies with dataset scale and subset size, leaving
general curation rules open. Finally, integrating target property predictors directly into the RL
reward---alongside larger unit cells and broader chemical spaces---offers a direct path from
post-hoc screening to inverse design of functional materials.

\section{Methods}
\label{sec:method}

\subsection{Pretraining: architecture and flow matching}
\label{sec:method-pretrain}

\subsubsection{Architecture}
\label{sec:method-arch}

The Transformer in Figure~\ref{fig:arch}b maps a noisy crystal state and a flow time to a
velocity for each channel. Its architecture is independent of the choice of flow-matching
paths. We represent a crystal with $N$ atoms as $x = (H, F, y)$, comprising type features
$H\in\mathbb{R}^{N\times d_H}$, fractional coordinates $F\in[0,1)^{N\times 3}$, and a
six-dimensional lattice latent $y$ encoding three cell lengths and three angles. Each atom is one
token, and the cell contributes one further token. Elements are embedded as continuous descriptor
vectors compressed using PCA \citep{hadziveljkovic2026crystalite}, and decoded by
cosine nearest-neighbour snapping to element prototypes; this keeps the type channel a genuine
regression target compatible with a continuous flow.

\textbf{Variable atom count.} A fixed set of input tokens cannot otherwise change the number of
atoms in a generated cell. We pad crystals to the maximum cell size and represent the
\emph{null species} \citep{okhotin2025miad} with a learned unit-norm prototype in the element
vocabulary. Padded tokens target this prototype and uniformly sampled coordinates; type loss covers
every token, whereas coordinate loss covers only real atoms. Tokens decoded as null are removed, so
atom count is generated jointly with composition rather than supplied to the sampler.

The pre-norm trunk uses DiT-style adaptive LayerNorm conditioning on flow time, zero-initialized
modulation and residual gates, and a parameter-free LayerNorm before each residual gate
(Supplementary Section~\ref{app:config}). Zero initialization makes each new block initially approximate the
identity, while the additional normalization prevents residual scale from drifting over the long
training schedule.

\textbf{Crystal-periodic geometric attention.} We combine a crystal-periodic extension of rotary
position embedding (RoPE) \citep{su2024roformer} with Crystalite's Geometry Enhancement Module
(GEM) \citep{hadziveljkovic2026crystalite}. For one attention head,
\begin{equation}
  \operatorname{Attn}_i(Q,K,V)
    = \sum_j \operatorname{softmax}_j\!\left(
      \frac{q_i^\top R_{ij}k_j}{\sqrt{d_h}}+(B_{\mathrm{GEM}})_{ij}
    \right)v_j,
  \label{eq:geometric-attention}
\end{equation}
where $q_i,k_j,v_j$ are query, key, and value vectors, and $d_h$ is the head dimension.
Let $R_i=R(f_i)$ for an atom token and $R_i=I$ for the lattice token.
Then $R_{ij}=R_i^\top R_j$ for all token pairs.
For atom--atom pairs, this product depends only on the relative fractional
coordinates and is therefore independent of the cell origin. The dyadic
integer multiples of $2\pi$ ensure periodicity under lattice translations,
while GEM adds lattice-metric pairwise geometry.

\subsubsection{Lattice-aware flow matching}
\label{sec:method-paths}

Algorithm~\ref{alg:jfm} constructs the joint flow-matching target: element features and
lattice latents follow Euclidean paths, while fractional coordinates follow a lattice-metric
periodic path. We use $t=0$ for noise and $t=1$ for data.

\begin{algorithm}[H]
  \caption{Joint flow-matching training objective.}
  \label{alg:jfm}
  \small
  \begin{algorithmic}[1]
    \Require $x_1=(H_1,F_1,y_1)$; $G=LL^\top$; $\mathcal C=\{H,F,y\}$;
      $(\mu_y,\sigma_y)$; $\{\eta_c,\lambda_c\}_{c\in\mathcal C}$; $N_{\mathrm{steps}}$
    \State $t\sim\operatorname{LogitNormal}(0,1)$;
      $H_0,\tilde y_0\sim\mathcal{N}(0,I)$;
      $F_0\sim\mathcal{U}(-\tfrac12,\tfrac12)^3$
    \Statex \textbf{Euclidean paths} \emph{($y$ is whitened)}
    \State $(H_t,v_H^*)\gets\big((1-t)H_0+tH_1,\ H_1-H_0\big)$;
      $\tilde y_1\gets(y_1-\mu_y)\oslash\sigma_y$
    \State $(\tilde y_t,v_y^*)\gets
      \big((1-t)\tilde y_0+t\tilde y_1,\ \tilde y_1-\tilde y_0\big)$
    \Statex \textbf{Lattice-aware periodic path}
    \State $\displaystyle \Delta_i\gets
      \operatorname*{arg\,min}_{\delta\in F_{1,i}-F_{0,i}+\mathbb{Z}^3}
      \delta^\top G\delta$, $\quad\forall i$
    \State $F_t\gets\operatorname{wrap}(F_0+t\Delta)$
    \State $\mathrm{mask}_i\gets\mathbf{1}[i\text{ is a real atom}]$;
      $\displaystyle\bar\Delta\gets\frac{\sum_i\mathrm{mask}_i m_i\Delta_i}{\sum_i\mathrm{mask}_i m_i}$;
      $v_F^*\gets\Delta-\bar\Delta$
    \Statex \textbf{Bridge perturbation and prediction}
    \State $\varepsilon_c\sim\mathcal{N}(0,I)$;
      $\tilde x_t^c\gets x_t^c+4\eta_c t(1-t)N_{\mathrm{steps}}^{-1/2}\varepsilon_c$,
      $c\in\mathcal C$;
      $\tilde F_t\gets\operatorname{wrap}(\tilde F_t)$
    \State $\hat v\gets v_\theta\bigl(\tilde H_t,
      \operatorname{mod}_1(\tilde F_t+\tfrac12),
      \sigma_y\odot\tilde y_t+\mu_y,t\bigr)$
    \Statex \textbf{Shared velocity-matching loss}
    \State $\mathrm{mask}_F=\mathrm{mask}$, $\mathrm{mask}_H=\mathrm{mask}_y=\mathbf{1}$;
      $\mathcal{L}_c\gets\lVert\mathrm{mask}_c\odot(\hat v_c-v_c^*)\rVert_2^2$,
      $c\in\mathcal C$;
      $\mathcal{L}_{\mathrm{FM}}\gets\sum_{c\in\mathcal C}\lambda_c\mathcal{L}_c$
    \State \Return $\mathcal{L}_{\mathrm{FM}}$
  \end{algorithmic}
\end{algorithm}

The periodic path follows the full minimum-image displacement $\Delta$, whereas the velocity target
subtracts the mass-weighted mean over real atoms, $v_F^*=\Delta-\bar\Delta$, where $m_i$ denotes
atomic mass. This removes an arbitrary translation of the entire crystal. The bridge perturbation
leaves both endpoints unchanged and provides a shared noise design connecting pretraining to RL
exploration.

\textbf{Pretraining cost.} In a separate timing run, the 67.54M-parameter model completed
2.5 million pretraining steps in 18.76 hours on one NVIDIA RTX PRO 5000 Blackwell GPU
with a global batch size of 128. This time includes periodic validation and generation
evaluations and excludes SFT and RL (Supplementary Table~\ref{tab:compute}).

\subsection{Post-training: supervised fine-tuning, then reinforcement learning}
\label{sec:rl}

Flow matching learns the training distribution but does not directly optimize discovery objectives.
We therefore combine supervised fine-tuning to establish a suitable starting distribution with
reinforcement learning to improve thermodynamic quality, novelty, and diversity. Both stages refine
the same velocity field without changing the architecture. An interatomic potential provides stability
estimates for the terminal reward, while policy updates require no learned value function.

\subsubsection{Supervised fine-tuning}
\label{sec:method-sft}

QB-SFT acts as a controlled distribution intervention that adapts the pretrained generative
prior and provides a suitable initialization for subsequent RL
optimization (Supplementary Section~\ref{app:sft}). During SFT, the model and flow-matching loss remain
unchanged, while the training data are replaced by a subset selected from the original training split.
Selecting the top-$k$ structures with the lowest energy above hull ($E_{\mathrm{hull}}$) can reduce chemical and structural
coverage, whereas random selection provides no explicit preference for thermodynamic quality.
Our procedure moves
probability mass toward low-energy structures while retaining chemically and geometrically
informative variation.

Concretely, QB-SFT first constructs low-energy candidate pools, with separate on-hull and near-hull
allocations to control the stable--metastable balance. Within each pool, it allocates tempered quotas
over element-count, atom-count, and crystal-system strata. Candidates receive soft energy weights
with a clipped full-set/core element-incidence correction. Weighted farthest-point sampling then
preserves structural coverage using lattice features and the radial distribution function (RDF).
We vary the on-hull fraction at fixed subset size and energy threshold
(Supplementary Sections~\ref{app:sft-algo} and~\ref{app:sft-analysis}).

For the main results, we select 5,000 structures from MP-20 and 115,000 from Alex-MP-20.
Both subsets use $T=0.025\,\eV/\mathrm{atom}$ and an on-hull fraction of zero.
We fine-tune for 50,000 steps on each dataset and report results from the best checkpoint.

\subsubsection{Reinforcement learning}
\label{sec:method-rl}

\textbf{Terminal objective.} Starting from the SFT model, we further optimize the flow using
physical feedback evaluated on the final generated crystal. The objective is
\begin{equation}
  J(\theta)=\E_{\tau\sim\pi_\theta}\left[R\!\left(C(x_{t_T})\right)\right],
  \label{eq:rl-objective}
\end{equation}
where $t_T$ is the terminal rollout time, $C$ decodes the terminal state into a crystal, and $R$
is evaluated after relaxation. This enables
optimization of non-differentiable objectives such as $E_{\mathrm{hull}}$, chemical
validity, and structural novelty.

\textbf{Stochastic flow policy.}
To connect pretraining with RL exploration, we reuse the noise design of the pretraining bridge
perturbation to construct stochastic flow transitions. The learned velocity field $v_\theta(x_t,t)$
determines the transition mean, while the added noise enables exploration during RL. For channel $c$,
\begin{equation}
  x^c_{t_{k+1}}
  =
  \underbrace{
    x^c_{t_k}
    +
    \Delta t_k\,
    v^c_\theta(x_{t_k},t_k)
  }_{\mu^c_{\theta,k}}
  +
  \sigma^c_k\,\epsilon^c_k,
  \qquad
  \sigma^c_k
  =
  \eta_c\,4t_k(1-t_k)\sqrt{|\Delta t_k|},
  \label{eq:sde-step}
\end{equation}
where $\epsilon^c_k\sim\mathcal{N}(0,I)$.
Nonzero exploration variance gives each transition a tractable probability density.
Fractional-coordinate transitions are wrapped to the fundamental domain, and their likelihood
is evaluated using the nearest periodic image. At inference, we use the deterministic flow
sampler of Section~\ref{sec:method-sampling}.

\textbf{Critic-free terminal policy optimization.}
For a rollout batch of $B$ trajectories, we standardize the terminal returns within the batch,
\begin{equation}
  A_i
  =
  \frac{R_i-\overline{R}}
       {s_R+\epsilon_A},
  \label{eq:rl-advantage}
\end{equation}
following the group-relative normalization of \citet{shao2024deepseekmath}, and do not train a
separate value function. The same trajectory-level advantage $A_i$ is assigned to the selected
transitions of trajectory $i$. The resulting critic-free policy objective is
\begin{equation}
  \mathcal{L}_{\mathrm{PG}}
  =
  -\frac{1}{B|\mathcal{S}|}
  \sum_{i=1}^{B}
  \sum_{k\in\mathcal{S}}
  A_i\,
  \log
  \pi_\theta
  \left(
    x_{i,t_{k+1}}
    \mid
    x_{i,t_k},t_k
  \right),
  \label{eq:rl-policy-gradient}
\end{equation}
where \(\mathcal S\) is a stratified subset of flow transitions with nonzero exploration variance used for gradient computation.

The full trajectory is always retained for terminal decoding and reward evaluation; transition
subsampling only reduces the memory cost of backpropagation.

To constrain policy drift during terminal reward optimization, we regularize each update
against a periodically refreshed frozen reference policy,
\begin{equation}
  \mathcal{L}_{\mathrm{RL}}
  =
  \mathcal{L}_{\mathrm{PG}}
  +
  \beta\,\mathcal{L}_{\mathrm{ref}}.
  \label{eq:rl-total-loss}
\end{equation}
The reference term is
\begin{equation}
\mathcal{L}_{\mathrm{ref}}
=
\frac{1}{B|\mathcal{S}|}
\sum_{i=1}^{B}
\sum_{k\in\mathcal{S}}
K_{i,k},
\qquad
K_{i,k}
=
\frac{1}{D_i}
\sum_c
\frac{
\left\|
\mu^c_{\theta,k}
-
\mu^c_{\mathrm{ref},k}
\right\|^2_{\mathcal A_c}
}{
2(\sigma^c_k)^2
},
\label{eq:reference-displacement}
\end{equation}
where $D_i$ is the number of active scalar degrees of freedom for trajectory
$i$ and $\mathcal A_c$ denotes the active entries of channel $c$.
The reference constrains policy drift while allowing reward-guided refinement.

\textbf{Terminal reward.}
The reward balances thermodynamic quality with chemical validity and distributional coverage.
As in CrystalFormer-RL \citep{cao2026reinforcement}, we use energy above the convex hull
as a stability signal. We clip the energy penalty and add bonuses for
near-hull structures,
$E_{\mathrm{hull}}\leq0.1\,\eV/\mathrm{atom}$,
and stable structures,
$E_{\mathrm{hull}}\leq0$.
We further include SMACT-based chemical validity \citep{davies2019smact} and composition- and
structure-level novelty and diversity \citep{park2025guiding}. Active reward components are standardized over finite-energy
structures before aggregation.

NequIP is used to relax and score decoded terminal structures for stability-related rewards and is not differentiated through. The transition-likelihood construction, reference regularization,
reward definition, relaxation protocol, and training hyperparameters
are given in Supplementary Section~\ref{app:rl}.

\subsection{Deterministic sampling with time shift and anti-annealing}
\label{sec:method-sampling}

Let $t_i=i/N$ for $i=0,\ldots,N$. For atom types, fractional coordinates, and the lattice,
we shift each grid time $t$ to $t\,\frac{s+1}{st+1}$, with $s>-1$. We jointly tune $s$
and the strength $a$ of FlowMM's coordinate anti-annealing \citep{miller2024flowmm}.
The Euler update for fractional coordinates is
\begin{equation}
  F_{i+1}=\operatorname{wrap}\!\left[
    F_i+
    \left(t_{i+1}\frac{s+1}{s t_{i+1}+1}
         -t_i\frac{s+1}{s t_i+1}\right)
    \left(1+a\,t_i\frac{s+1}{s t_i+1}\right)v^F_{\theta,i}
  \right],
  \label{eq:aa}
\end{equation}
where the first parenthesis is the interval between the two shifted times. At the shifted
start of this interval, the model predicts the coordinate velocity $v^F_{\theta,i}$ and
anti-annealing scales it by the second factor. At $s=0$ the grid is uniform. For $s>0$,
the slope of the shifted time, $(s+1)/(st+1)^2$, decreases along the trajectory, giving
larger time steps near noise and smaller ones near the crystal.
Supplementary Figure~\ref{fig:sampling-sweep-mp20} shows how the combined
\sun{} and \msun{} rate varies with $a$ and $s$ after RL on MP-20.

\section*{Acknowledgements}

We thank FieldQuanta Technology Co., Ltd., Dingshun Lv, Changsu Cao, and Yaojian Chen
for resource support, and Peihang Li and Dongyun Zou for helpful discussions on the manuscript.
We also thank Haosen Guan for contributing ideas to this work.

\clearpage
\begingroup
\small
\setlength{\parskip}{2pt}
\setlength{\bibsep}{2pt}
\bibliographystyle{citation-order}
\bibliography{references}
\endgroup
\clearpage
\appendix
\setcounter{figure}{0}
\setcounter{table}{0}
\setcounter{equation}{0}
\renewcommand{\thesection}{S\arabic{section}}
\renewcommand{\thefigure}{S\arabic{figure}}
\renewcommand{\thetable}{S\arabic{table}}
\renewcommand{\theequation}{S\arabic{equation}}
\renewcommand{\theHsection}{supp.\arabic{section}}
\renewcommand{\theHfigure}{supp.\arabic{figure}}
\renewcommand{\theHtable}{supp.\arabic{table}}
\renewcommand{\theHequation}{supp.\arabic{equation}}
\pdfbookmark[0]{Supplementary Information}{supplement}
\begin{center}
  {\Large\bfseries Supplementary Information\par}
\end{center}

\vspace{0.5em}
\noindent\textbf{Contents}
\begin{itemize}\setlength{\itemsep}{2pt}\setlength{\parskip}{0pt}
  \item \textbf{Section~\ref{app:protocol}:} \hyperref[app:protocol]{Experimental setup and evaluation protocols}
  \item \textbf{Section~\ref{app:ablation}:} \hyperref[app:ablation]{Pretraining and architectural ablations}
  \item \textbf{Section~\ref{app:sft}:} \hyperref[app:sft]{Quality-balanced supervised fine-tuning}
  \item \textbf{Section~\ref{app:rl}:} \hyperref[app:rl]{Reinforcement learning}
  \item \textbf{Section~\ref{app:sampling-optimization}:} \hyperref[app:sampling-optimization]{Inference-time sampling optimization}
  \item \textbf{Section~\ref{app:additional}:} \hyperref[app:additional]{Robustness and distributional analysis}
  \item \textbf{Section~\ref{app:discovery}:} \hyperref[app:discovery]{Materials rediscovery and discovery}
  \item \textbf{Section~\ref{app:compute}:} \hyperref[app:compute]{Pretraining cost and comparison with other crystal generators}
\end{itemize}
\vspace{0.5em}

\section{Experimental setup and evaluation protocols}
\label{app:protocol}

We evaluate two tasks. In de novo generation (DNG) the model produces composition and geometry
together and is scored against a reference corpus; in crystal structure prediction (CSP) the
composition of a held-out crystal is supplied and the model must recover its structure. This
supplement defines each reported quantity and the settings behind it.

\subsection{Benchmark and sample budget}
\label{app:eval-budget}

We use LeMat-GenBench \citep{betala2025lematgenbench} for the main DNG comparison.
It standardizes the validity, uniqueness, novelty and stability metrics introduced with
MatterGen \citep{zeni2025mattergen}. Baselines in Tables~\ref{tab:lemat}
and~\ref{tab:lemat-alex} come from the public leaderboard.
Unless otherwise stated, we pool 250 crystals from each of ten sampling seeds
($N_{\mathrm{gen}}=2{,}500$) for each \model{} DNG evaluation with LeMat-GenBench.
We pre-relax the structures locally with NequIP and submit them to LeMat-GenBench
without filtering for novelty or uniqueness.
The analyses in Section~\ref{app:additional} use the same sample size per model
or training stage.

\subsection{De novo generation metrics}
\label{app:eval-dng}

\textbf{Validity.} Composition validity is decided by SMACT \citep{davies2019smact}, which tests
whether the generated stoichiometry admits a charge-neutral oxidation-state assignment. Structure
validity requires the decoded cell to be constructible as a periodic structure and its minimum
non-self interatomic distance to satisfy $d_{\min}(C)\ge 0.5\,\text{\AA}$. Overall validity requires
both checks, with the remaining structural gates and the treatment of rejected samples as
implemented in LeMat-GenBench. These rates are reported for interpretability; they are not the
eligibility filter for the metrics below.

\textbf{Uniqueness, novelty, and UN.} Structure comparisons use pymatgen's StructureMatcher
\citep{ong2013pymatgen}; two crystals are duplicates when the matcher returns a valid alignment.
Uniqueness is the fraction of evaluated structures remaining once duplicates are collapsed, novelty
the fraction matching no structure in the reference corpus, and UN the rate of structures that are
both. The matcher tolerances, the reference corpus of each track, and the construction of the
unique-and-novel set are those of LeMat-GenBench \citep{betala2025lematgenbench}.

\textbf{Thermodynamic competitiveness.} LeMat-GenBench evaluates the submitted structures using an ensemble of MACE-MP, UMA, and Orb-v3, with corresponding MLIP-specific convex hulls constructed from LeMat-Bulk
\citep{betala2025lematgenbench}. The two stability events are defined to be disjoint,
\begin{equation}
  \mathcal{S}=\{C:E_{\mathrm{hull}}(C)\le 0\},
  \qquad
  \mathcal{M}=\{C:0<E_{\mathrm{hull}}(C)\le 0.1\,\eV/\mathrm{atom}\}.
  \label{eq:thresholds}
\end{equation}
Writing $\mathcal{U}$ for the unique-and-novel subset of the $N_{\mathrm{gen}}$ generated crystals,
\begin{equation}
  \sun{} = \frac{|\mathcal{U}\cap\mathcal{S}|}{N_{\mathrm{gen}}},
  \qquad
  \msun{} = \frac{|\mathcal{U}\cap\mathcal{M}|}{N_{\mathrm{gen}}},
  \label{eq:sun}
\end{equation}
which are joint rates over one set rather than products of independently measured marginals, and are
disjoint from each other. Their sum is therefore the fraction of generated crystals that are unique,
novel, and within $0.1\,\eV/\mathrm{atom}$ of the hull, counted once. The hull snapshot, energy
corrections, and treatment of failed relaxations follow LeMat-GenBench.

\textbf{Pre-relaxation.} We distinguish structures submitted as generated from
those pre-relaxed before evaluation. Section~\ref{app:stability-dist} compares
the three LeMat-GenBench evaluators, and Section~\ref{app:eval-prerelax} varies
the potential used for pre-relaxation.

\subsection{Crystal structure prediction metrics}
\label{app:csp-evaluation}

\textbf{Standard splits.} We report four-seed means for \model{} on the full MP-20 and
MPTS-52 test splits. For CSP@$k$, the deterministic sampler generates $k$ candidates per composition from
independent noise draws, with separate pools for $k=1$ and $k=20$. Match rate is the
fraction of targets with at least one match under pymatgen's \texttt{StructureMatcher}
(v2024.11.13), using the CDVAE and DiffCSP tolerances \citep{xie2022cdvae,jiao2023diffcsp}
(\texttt{stol}$=0.5$, \texttt{ltol}$=0.3$, \texttt{angle\_tol}$=10^\circ$).
RMSE averages the smallest RMS distance for each matched target, normalized by $(V/N)^{1/3}$.

\textbf{Polymorph-aware split.} We train \model{} from scratch without RL on the
MP-20-polymorph-split \citep{martirossyan2025structure}, which keeps each reduced
composition in a single split. We generate one candidate per test structure and evaluate
all $9{,}032$ references with the unfiltered OMatG protocol and the same matching
tolerances. METRe is the percentage of references matched by any candidate of the same
composition. RMSE uses the closest match for each matched reference, while cRMSE also
includes unmatched references with a penalty of $0.5$. For $m=\mathrm{METRe}/100$,
\begin{equation}
  \mathrm{cRMSE}=m\,\mathrm{RMSE}+(1-m)\,0.5.
  \label{eq:crms-polymorph}
\end{equation}

We evaluated Crystalite at CSP@20 for Table~\ref{tab:csp-main}. We used Table~3 of
\citet{hollmer2026irl} for both OMatG models on the standard splits and for OMatG-IRL
on the polymorph-aware split. The remaining polymorph-aware baselines come from
Table~2 of \citet{martirossyan2025structure}.

\section{Pretraining and architectural ablations}
\label{app:ablation}

\subsection{Model architecture and training configuration}
\label{app:config}

In Algorithm~\ref{alg:jfm}, $N_{\mathrm{steps}}=150$ sets the scale of the bridge
perturbation during training. At inference, we integrate the velocity field with
150 Euler steps. In the original run, each of two GPUs processed 64 examples per step.
Section~\ref{app:compute} gives timings for this configuration and a single-GPU run.

\begin{table}[!htbp]
  \papertablesetup
  \caption{Pretraining and sampling configuration for de novo generation.}
  \label{tab:config}
  \setlength{\tabcolsep}{2.5pt}
  \begin{tabular*}{\linewidth}{@{\extracolsep{\fill}}llll@{}}
    \toprule
    \multicolumn{2}{c}{Architecture} & \multicolumn{2}{c}{Training and sampling} \\
    \cmidrule(lr){1-2}\cmidrule(lr){3-4}
    Trainable parameters & 67.54M                  & Global batch & 128 \\
    Transformer width    & 512                     & Learning rate & $2\times10^{-4}$, 2000 warmup \\
    Layers / heads       & 14 / 16                 & Optimizer & AdamW $(0.9,0.95)$, wd $10^{-2}$ \\
    Block                & AdaLN-zero $+$ sandwich norm & Training steps & $2.5\times10^{6}$ \\
    Atom tokenization    & continuous, PCA $d_H{=}16$ & Precision / EMA & \texttt{bf16} / 0.9999 \\
    Coordinate encoding  & rotary (3D, dyadic)     & Gradient guard & skip non-finite steps \\
    Velocity heads       & scaled $\tanh$; coord. fractional & $(\lambda_H,\lambda_F,\lambda_y)$ & $(2, 50, 20)$ \\
    GEM                  & shared across layers    & Coordinate loss & Fractional velocity MSE \\
    Distance / edge bias & enabled / enabled       & Time distribution & logit-normal $(0,1)$ \\
    Edge-bias dims       & 256 hid., 12 freq., 32 RBF & $(\eta_H,\eta_F,\eta_y)$ & $(0.05, 0.20, 0.40)$ \\
    Noise gate           & enabled                 & Whitening / frac.\ path & lattice / torus \\
    PBC search radius    & 1                       & Sampling & 150 Euler steps \\
    Max atoms per cell   & 20                      & Sampling weights & EMA \\
    Variable atom count  & null species            & Training perturbation $N_{\mathrm{steps}}$ & 150 \\
    \bottomrule
  \end{tabular*}
\end{table}

\subsection{Component ablations}
\label{app:ablation-components}

We train \model{} (PT) and three single-component ablations for $2.5$M steps each
(Table~\ref{tab:config}). \emph{No null species} samples atom counts from an external
distribution instead of generating them through null tokens. \emph{No rotary} replaces
rotary attention with absolute Fourier coordinate embeddings. \emph{Identity metric}
replaces the lattice Gram matrix $G$ by the identity in minimum-image selection while
retaining the periodic path (Algorithm~\ref{alg:jfm}).

\begin{figure}[!htbp]
  \centering
  \includegraphics[width=\linewidth]{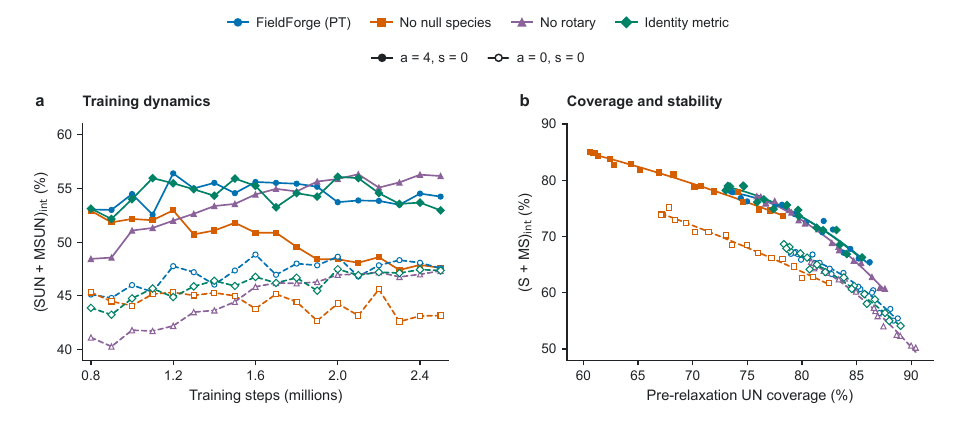}
  \caption{Null species improve discovery yield, rotary attention accelerates early
  learning, and anti-annealing increases mean yield across all four model variants.
  The subscript $\mathrm{int}$ denotes internal evaluation using the training set
  for novelty and NequIP for stability.
  \textbf{a}, Combined \sun{}+\msun{} yield at 18 matched training checkpoints.
  \textbf{b}, Fraction of stable or metastable structures (S+MS) versus pre-relaxation
  UN coverage. Curves show separate quadratic fits over each observed coverage range.
  Colours and shapes identify models. Filled markers and solid lines denote $a=4, s=0$,
  and open markers and dashed lines denote $a=0, s=0$.}
  \label{fig:ablation-rope}
  \label{fig:ablation-plane}
\end{figure}

\textbf{Fast internal evaluation.} We track 18 matched checkpoints from $0.8$M to
$2.5$M steps at intervals of $0.1$M steps. At each checkpoint, we evaluate up to
2,500 relaxed structures per sampler using the same seed for $a=0, s=0$ and $a=4, s=0$.
We assess novelty against the training set and stability with NequIP. In
Figure~\ref{fig:ablation-rope}, $(\mathrm{SUN}+\mathrm{MSUN})_{\mathrm{int}}$ is the
fraction of structures that are unique, novel and either stable or metastable.

\textbf{LeMat-GenBench evaluation.} LeMat-GenBench checks novelty against LeMat-Bulk
and assesses stability with MACE-MP, UMA and Orb-v3 \citep{betala2025lematgenbench}.
For both sampling settings, Table~\ref{tab:ablation-lemat} reports results at each
model's best checkpoint.

\begin{table}[!htbp]
  \papertablesetup
  \caption{Component ablations on MP-20 evaluated with LeMat-GenBench after NequIP
  pre-relaxation.}
  \label{tab:ablation-lemat}
  \begin{tabular*}{\linewidth}{@{\extracolsep{\fill}}l*{10}{c}@{}}
    \toprule
    \dngheader{Variant}
    \midrule
    \multicolumn{11}{@{}l}{\emph{$a=4, s=0$}} \\
    \model{} (PT)                & 97.68 & 96.56 & 59.12 & 11.28 & 57.08 & 3.12 & 29.88 & 0.0809 & $-0.9203$ & 0.0732 \\
    \quad No null species              & 98.28 & 97.84 & 47.88 & 14.56 & 61.44 & 2.92 & 25.40 & 0.0625 & $-0.8990$ & 0.0718 \\
    \quad No rotary                    & 97.28 & 97.16 & 52.80 & 12.36 & 60.32 & 2.96 & 28.40 & 0.0712 & $-0.9187$ & 0.0704 \\
    \quad Identity metric              & 97.48 & 97.40 & 61.32 & 9.56 & 54.20 & 2.96 & 28.48 & 0.0901 & $-0.9173$ & 0.0777 \\
    \midrule
    \multicolumn{11}{@{}l}{\emph{$a=0, s=0$}} \\
    \model{} (PT)                & 97.28 & 97.04 & 59.68 & 10.08 & 51.80 & 2.04 & 26.44 & 0.0928 & $-0.8518$ & 0.1115 \\
    \quad No null species              & 96.64 & 96.32 & 53.44 & 12.28 & 52.72 & 2.16 & 21.92 & 0.0834 & $-0.8602$ & 0.1249 \\
    \quad No rotary                    & 96.68 & 95.96 & 60.12 & \phantom{0}8.72 & 49.56 & 1.44 & 24.52 & 0.1020 & $-0.8378$ & 0.1230 \\
    \quad Identity metric              & 97.24 & 97.16 & 57.92 & \phantom{0}9.68 & 52.16 & 1.76 & 24.76 & 0.0915 & $-0.8586$ & 0.1159 \\
    \bottomrule
  \end{tabular*}
\end{table}

With $a=0, s=0$, \model{} (PT) achieves a combined
\sun{}+\msun{} yield of $28.48\%$. Removing null species reduces this yield by
$4.40$ percentage points, removing rotary attention by $2.52$ points and using the
identity metric by $1.96$ points. The mean internal losses across the 18 checkpoints
follow the same ordering under the base sampler (Figure~\ref{fig:ablation-rope}a).

\textbf{Rotary attention accelerates early learning.} At $0.8$M steps, PT reaches
internal combined yields of $45.12\%$ with $a=0, s=0$ and $53.04\%$ with $a=4, s=0$
(Figure~\ref{fig:ablation-rope}a). The first \emph{No rotary} checkpoints to reach
these levels occur at $1.6$M and $1.4$M steps, respectively. The gap narrows with
training. With $a=0, s=0$, it falls to $0.24$ percentage points at $2.5$M steps.
With $a=4, s=0$, \emph{No rotary} overtakes PT at $1.9$M steps and stays ahead
through $2.5$M.

\textbf{Null species preserve novel coverage.} With $a=0, s=0$,
removing null species increases the stable and metastable fractions but lowers novelty
from $59.68\%$ to $53.44\%$. This variant also has the lowest combined yield under
both samplers. The type-loss weight was tuned jointly for null decisions and element
classification, so the comparison measures their combined effect.

\textbf{Lattice-aware paths and sampling.} With the base sampler, replacing the
lattice metric with the identity lowers the mean internal yield by $1.07$ percentage
points. Under anti-annealing, the two means coincide to two decimal places.
Across all four models, anti-annealing increases the mean fraction of stable or
metastable structures and reduces pre-relaxation UN coverage
(Figure~\ref{fig:ablation-plane}b). The combined yield rises for all four models,
with the smallest gain for \emph{No null species} (Figure~\ref{fig:ablation-rope}a).

\subsection{Model capacity and discovery performance}
\label{app:model-capacity}

\begin{table}[H]
  \papertablesetup
  \caption{Model capacity and discovery yield on the MP-20 track of LeMat-GenBench.
  All \model{} variants use $a=4, s=0$.}
  \label{tab:model-capacity}
  \begin{tabular*}{\linewidth}{@{\extracolsep{\fill}}lrrrr@{}}
    \toprule
    Model & Parameters (M) & \sun{} (\%)$\uparrow$ & \msun{} (\%)$\uparrow$
      & \sun{}+\msun{} (\%)$\uparrow$ \\
    \midrule
    MCFlow-S \citep{seong2026mcflow}                & $\approx34$  & 0.70 & 18.90 & 19.60 \\
    MatterGen \citep{seong2026mcflow}               & $\approx47$  & 0.20 & 15.00 & 15.20 \\
    Crystalite \citep{hadziveljkovic2026crystalite} & $\approx67$  & 1.50 & 22.60 & 24.10 \\
    MCFlow-B \citep{seong2026mcflow}                & $\approx134$ & 0.70 & 11.90 & 12.60 \\
    MCFlow-L \citep{seong2026mcflow}                & $\approx464$ & 0.50 &  9.30 &  9.80 \\
    \midrule
    \model{}-9M (PT)  & $\approx9$  & 1.48 & 27.72 & 29.20 \\
    \model{}-17M (PT) & $\approx17$ & 2.20 & 30.72 & 32.92 \\
    \model{}-27M (PT) & $\approx27$ & 2.36 & 30.52 & 32.88 \\
    \model{}-67M (PT) & $\approx67$ & 3.12 & 29.88 & 33.00 \\
    \bottomrule
  \end{tabular*}
\end{table}

The $17$M model reaches $32.92\%$ combined \sun{}+\msun{} yield, within $0.08$
percentage points of the $67$M model ($33.00\%$) with about one quarter of its
parameters. The larger model gains $0.92$ percentage points in \sun{} but loses
$0.84$ points in \msun{}. At approximately $67$M parameters, \model{} exceeds
Crystalite by $8.90$ percentage points in combined yield. Architecture, training
compute and pre-relaxation protocols vary across model families.

\section{Quality-balanced supervised fine-tuning}
\label{app:sft}

\subsection{Data-selection algorithm}
\label{app:sft-algo}

For the main QB-SFT runs, we select $K=5{,}000$ structures from MP-20 and
$K=115{,}000$ from Alex-MP-20, using $T=0.025\,\eV/\mathrm{atom}$ and zero
on-hull fraction for both datasets.

\textbf{Step 1. Candidate pools.} We split the low-energy core
($E_{\mathrm{hull}}\le T$) into on-hull structures
($|E_{\mathrm{hull}}|\le\epsilon_{\mathrm{hull}}$) and near-hull structures
($\epsilon_{\mathrm{hull}}<E_{\mathrm{hull}}\le T$), with
$\epsilon_{\mathrm{hull}}=10^{-8}\,\eV/\mathrm{atom}$. For a target on-hull
fraction $f$, we select $\operatorname{round}(fK)$ and
$K-\operatorname{round}(fK)$ structures from the two pools, respectively.
If a pool is too small, we retain all its members and fill the shortfall by
priority $w$ (Step~4). We report the realized on-hull fraction $f_{\mathrm{on}}$.

\textbf{Step 2. Stratified quotas.} Within each pool, we group structures by
element count $b_e\in\{1,2,3,4,5+\}$, atom count
$b_n\in\{1$--$4,5$--$8,9$--$12,13$--$16,17$--$20,21+\}$ and crystal system $b_c$.
For each stratum $s=(b_e,b_n,b_c)$ with $N_s$ candidates, we set the quota
\begin{equation}
  q_s \propto N_s^\alpha,\qquad \alpha=0.7.
  \label{eq:sft-quota}
\end{equation}
The exponent gives rarer strata greater relative weight. We use the largest-remainder
method to make the integer quotas sum to the target pool size.

\textbf{Step 3. Energy weighting.} Within the energy threshold $T$, we give
lower-energy structures higher priority. For $e_x=\max(E_{\mathrm{hull}}(x),0)$,
\begin{equation}
  w_Q(x)=\exp\left(-e_x/\tau\right),
  \qquad \tau=0.02\ \eV/\mathrm{atom}.
  \label{eq:sft-quality}
\end{equation}

\textbf{Step 4. Element-incidence correction.} To compensate for elements depleted by
energy filtering, we compare the fractions of structures containing element $Z$ in the
full training set and the low-energy core, $p_{\mathrm{full}}(Z)$ and
$p_{\mathrm{core}}(Z)$. For the set of elements $Z(x)$ in structure $x$, we use
\begin{equation}
  w_E(x)=\clip\left[
    \exp\left\{\gamma\,\frac{1}{|Z(x)|}
    \sum_{Z\in Z(x)}
    \log\frac{p_{\mathrm{full}}(Z)+\epsilon}
             {p_{\mathrm{core}}(Z)+\epsilon}\right\},
    w_{\min},w_{\max}\right],
  \label{eq:sft-element}
\end{equation}
with $(\gamma,w_{\min},w_{\max})=(0.5,0.5,2.0)$ and $\epsilon=10^{-6}$.
The final priority is $w(x)=w_Q(x)w_E(x)$.

\textbf{Step 5. Structural diversity.} In each stratum, we retain approximately
$4q_s$ candidates with the highest priorities for weighted farthest-point sampling.
Descriptors include scale-free lattice ratios, normalized cell angles,
$\log(V/N_{\mathrm{atoms}})$, clipped atom count and a 32-bin histogram
of minimum-image pair distances up to $8\,\text{\AA}$. We compute the histogram
from upper-triangular atom pairs using 27 periodic image shifts and normalize
the bin counts to sum to one. We standardize each descriptor dimension over the
full input set.

We start with the highest-priority candidate. Given the selected set $S_k$, we choose
\begin{equation}
  x_{k+1}=\arg\max_{x\notin S_k}
  \left[\frac{\min_{x_i\in S_k}d(x,x_i)}
  {\max_{x'\notin S_k}\min_{x_i\in S_k}d(x',x_i)}\right]
  \left[\frac{w(x)}{\max_{x'}w(x')}\right]^{\lambda},
  \qquad \lambda=0.25,
  \label{eq:sft-fps}
\end{equation}
where $d$ is Euclidean distance in descriptor space and the maximizations are over
the retained candidates in the current stratum. We merge the selections across
strata and energy pools.

\subsection{Data-selection ablations}
\label{app:sft-analysis}

On MP-20 at $K=5{,}000$, QB-SFT raises combined \sun{}+\msun{} yield by $2.72$
percentage points relative to random SFT. On Alex-MP-20 at $K=87{,}130$, yields
are similar for QB-SFT ($45.48\%$) and random SFT ($45.60\%$).
At the main subset sizes ($K=5{,}000$ and $115{,}000$, respectively) and
$f_{\mathrm{on}}=0$, raising $T$ from $0.025$ to $0.100\,\eV/\mathrm{atom}$
lowers combined yield on both datasets, although \msun{} increases on
Alex-MP-20 (Table~\ref{tab:sft-ablations}).
In both scans at $T=0.025\,\eV/\mathrm{atom}$, combined yield peaks at
$f_{\mathrm{on}}=0$ (Figure~\ref{fig:sft-onhull}d,e).

\begin{table}[H]
  \papertablesetup
  \caption{On-hull fraction scans and data-selection ablations. $K$ is the subset
  size, $T$ the energy threshold (eV/atom) and $f_{\mathrm{on}}$ the realized
  on-hull fraction. Yields are percentages.}
  \label{tab:sft-ablations}
  \begin{tabular*}{\linewidth}{@{\extracolsep{\fill}}lrrrrrr@{}}
    \toprule
    Setting & $K$ & $T$ & $f_{\mathrm{on}}$ & \sun{} & \msun{} & \sun{}+\msun{} \\
    \midrule
    \multicolumn{7}{@{}l}{\emph{MP-20, on-hull fraction scan (Figure~\ref{fig:sft-onhull}d)}} \\
    QB-SFT (main) &   5,000 & 0.025 & 0.0000 & 1.88 & 33.96 & 35.84 \\
    QB-SFT        &   5,000 & 0.025 & 0.3000 & 2.84 & 31.84 & 34.68 \\
    QB-SFT        &   5,000 & 0.025 & 0.5000 & 2.28 & 31.36 & 33.64 \\
    QB-SFT        &   5,000 & 0.025 & 0.6676 & 2.60 & 32.04 & 34.64 \\
    QB-SFT        &   5,000 & 0.025 & 0.7000 & 2.52 & 30.44 & 32.96 \\
    QB-SFT        &   5,000 & 0.025 & 1.0000 & 4.20 & 26.08 & 30.28 \\
    \midrule
    \multicolumn{7}{@{}l}{\emph{Alex-MP-20, on-hull fraction scan (Figure~\ref{fig:sft-onhull}e)}} \\
    QB-SFT (main) & 115,000 & 0.025 & 0.0000 & 4.92 & 42.36 & 47.28 \\
    QB-SFT        & 115,000 & 0.025 & 0.0379 & 4.24 & 41.28 & 45.52 \\
    QB-SFT        & 115,000 & 0.025 & 0.1137 & 2.96 & 41.96 & 44.92 \\
    QB-SFT        & 115,000 & 0.025 & 0.1894 & 3.84 & 40.12 & 43.96 \\
    QB-SFT        & 115,000 & 0.025 & 0.2652 & 2.92 & 39.24 & 42.16 \\
    QB-SFT        & 115,000 & 0.025 & 0.3788 & 3.36 & 38.20 & 41.56 \\
    \midrule
    \multicolumn{7}{@{}l}{\emph{MP-20, additional controls}} \\
    Random SFT    &   5,000 &   --- & 0.4380 & 3.00 & 30.12 & 33.12 \\
    QB-SFT        &   5,000 & 0.100 & 0.0000 & 1.96 & 32.56 & 34.52 \\
    QB-SFT        &  10,000 & 0.100 & 0.0000 & 3.04 & 31.40 & 34.44 \\
    \midrule
    \multicolumn{7}{@{}l}{\emph{Alex-MP-20, additional controls}} \\
    Random SFT    &  87,130 &   --- & 0.0807 & 2.16 & 43.44 & 45.60 \\
    QB-SFT        &  87,130 & 0.100 & 0.0000 & 1.88 & 43.60 & 45.48 \\
    QB-SFT        & 115,000 & 0.100 & 0.0000 & 2.04 & 43.24 & 45.28 \\
    \bottomrule
  \end{tabular*}
\end{table}

\subsection{Comparison with energy guidance and transfer to MatterGen}
\label{app:sft-cfg-transfer}

On MP-20, we compare QB-SFT with energy-conditioned classifier-free guidance
(CFG) at a guidance scale of 2. Of the four targets tested, $0.075\,\eV/\mathrm{atom}$
gives the highest combined yield for CFG. QB-SFT achieves a similar yield without
guidance at inference ($35.84\%$ versus $35.72\%$). Its higher \sun{} offsets a
lower \msun{} (Table~\ref{tab:sft-cfg-ff}). We use the resulting QB-SFT checkpoint
to initialize RL (Section~\ref{app:checkpoint-selection}).

\begin{table}[H]
  \papertablesetup
  \caption{Energy guidance and QB-SFT for \model{} on MP-20. CFG labels give the
  target energy above the hull in eV/atom. QB-SFT corresponds to PT--SFT in
  Table~\ref{tab:lemat}. Rates are percentages. Bold marks the highest combined yield.}
  \label{tab:sft-cfg-ff}
  \begin{tabular*}{\linewidth}{@{\extracolsep{\fill}}lrrrrrr@{}}
    \toprule
    Setting & Novel & Stable & Metastable & \sun{} & \msun{} & \sun{}+\msun{} \\
    \midrule
    CFG 0         & 49.28 & 16.44 & 57.96 & 4.64 & 25.84 & 30.48 \\
    CFG 0.025     & 64.08 &  8.92 & 57.88 & 1.92 & 33.40 & 35.32 \\
    CFG 0.050     & 68.48 &  5.68 & 57.00 & 0.88 & 34.28 & 35.16 \\
    CFG 0.075     & 71.12 &  4.68 & 56.44 & 1.00 & 34.72 & 35.72 \\
    \addlinespace[2pt]
    QB-SFT        & 63.56 &  9.00 & 57.00 & 1.88 & 33.96 & \textbf{35.84} \\
    \bottomrule
  \end{tabular*}
\end{table}

Because QB-SFT selects structures using only the training data, we can apply it
to MatterGen \citep{zeni2025mattergen} without changing the architecture. We train
the energy-conditioned model on MP-20 following the MatterGen protocol and use
1,800 updates for each SFT run. The main QB-SFT setting gives the highest \msun{}
and combined yield both with and without MatterSim pre-relaxation
(Table~\ref{tab:sft-cfg-mg}).

\begin{table}[H]
  \papertablesetup
  \caption{Energy guidance and fine-tuning for MatterGen on MP-20. CFG labels give
  the target energy above the hull in eV/atom. Numbers after QB-SFT give the
  on-hull fraction, which is $0.438$ for random SFT. Rates are percentages.
  Bold marks the highest combined yield in each block.}
  \label{tab:sft-cfg-mg}
  \begin{tabular*}{\linewidth}{@{\extracolsep{\fill}}lrrrrrr@{}}
    \toprule
    Setting & Novel & Stable & Metastable & \sun{} & \msun{} & \sun{}+\msun{} \\
    \midrule
    \multicolumn{7}{@{}l}{\emph{With MatterSim pre-relaxation}} \\
    Base          & 69.44 &  4.08 & 37.88 & 0.20 & 19.88 & 20.08 \\
    CFG 0         & 67.96 &  4.28 & 39.08 & 0.52 & 20.08 & 20.60 \\
    CFG 0.025     & 70.88 &  3.56 & 37.20 & 0.28 & 19.52 & 19.80 \\
    CFG 0.050     & 73.40 &  3.20 & 35.28 & 0.36 & 19.16 & 19.52 \\
    CFG 0.075     & 74.48 &  3.04 & 35.88 & 0.56 & 20.16 & 20.72 \\
    \addlinespace[2pt]
    Random SFT    & 68.44 &  4.00 & 40.04 & 0.48 & 21.68 & 22.16 \\
    QB-SFT 0.30   & 71.00 &  4.36 & 38.00 & 0.40 & 21.68 & 22.08 \\
    QB-SFT 0.50   & 72.76 &  3.72 & 36.28 & 0.48 & 21.64 & 22.12 \\
    QB-SFT 0.70   & 71.52 &  4.48 & 34.68 & 0.56 & 20.28 & 20.84 \\
    QB-SFT (main) & 69.36 &  3.80 & 42.12 & 0.92 & 23.36 & \textbf{24.28} \\
    \midrule
    \multicolumn{7}{@{}l}{\emph{Without pre-relaxation}} \\
    Base          & 69.80 &  2.20 & 33.44 & 0.12 & 14.48 & 14.60 \\
    CFG 0         & 67.80 &  3.32 & 35.80 & 0.44 & 16.08 & 16.52 \\
    CFG 0.025     & 70.88 &  2.76 & 32.60 & 0.16 & 14.92 & 15.08 \\
    CFG 0.050     & 73.44 &  2.20 & 30.84 & 0.32 & 14.32 & 14.64 \\
    CFG 0.075     & 74.48 &  2.32 & 30.24 & 0.36 & 14.52 & 14.88 \\
    \addlinespace[2pt]
    Random SFT    & 68.72 &  2.04 & 35.32 & 0.24 & 16.16 & 16.40 \\
    QB-SFT 0.30   & 71.04 &  2.40 & 33.72 & 0.16 & 16.24 & 16.40 \\
    QB-SFT 0.50   & 72.76 &  2.28 & 31.20 & 0.20 & 15.84 & 16.04 \\
    QB-SFT 0.70   & 71.40 &  2.16 & 30.16 & 0.16 & 14.44 & 14.60 \\
    QB-SFT (main) & 70.20 &  1.88 & 37.60 & 0.28 & 18.60 & \textbf{18.88} \\
    \bottomrule
  \end{tabular*}
\end{table}

\section{Reinforcement learning}
\label{app:rl}

\subsection{Stochastic flow transitions and reference regularization}
\label{app:rl-policy}

\textbf{Transition density.}
The stochastic policy of Equation~\eqref{eq:sde-step} is Gaussian within each
output channel. For the non-periodic type and lattice channels, the log density
over active scalars is
\begin{equation}
  \log\pi^c_\theta(a^c_k\mid s_k)
  =
  -\frac12
  \sum_{j\in\mathcal{A}_c}
  \left[
    \frac{
      (a^c_{k,j}-\mu^c_{\theta,k,j})^2
    }{
      (\sigma^c_k)^2
    }
    +
    \log\!\big(2\pi(\sigma^c_k)^2\big)
  \right],
  \label{eq:gaussian-logp}
\end{equation}
where $\mathcal{A}_c$ denotes the active entries of channel $c$.
Type and fractional-coordinate likelihoods are evaluated only over active atom
slots, whereas the lattice likelihood always contains its six scalar degrees of
freedom.

Fractional coordinates are periodic. The corresponding exact transition
density is therefore a wrapped Gaussian,
\begin{equation}
  p_{\mathbb{T}}(a\mid\mu,\sigma)
  =
  \sum_{n\in\mathbb{Z}^{d}}
  \mathcal{N}(a+n;\mu,\sigma^2I).
\end{equation}
Rather than evaluating the infinite image sum, we use the nearest periodic
residual
\begin{equation}
  \delta^{\mathrm{frac}}_k
  =
  \wrap\!\left(
    x^{\mathrm{frac}}_{t_{k+1}}
    -
    \mu^{\mathrm{frac}}_{\theta,k}
  \right),
  \qquad
  \wrap(z)=z-\operatorname{round}(z),
  \label{eq:minimage-residual}
\end{equation}
inside Equation~\eqref{eq:gaussian-logp}. This approximation is appropriate
when the transition mass is concentrated around a single periodic image and,
critically, treats actions separated only by a unit-cell boundary as nearby
rather than maximally distant.

The likelihood uses a componentwise torus wrap rather than a lattice-metric
search over periodic images. The log likelihood of one flow transition is
\begin{equation}
  \ell_{\theta,k}
  =
  \sum_c
  \log\pi^c_\theta(a^c_k\mid s_k).
  \label{eq:transition-logp}
\end{equation}

\textbf{Objective and safeguards.}
We minimize the total loss in Equation~\eqref{eq:rl-total-loss} using the transition
log likelihood $\ell_{\theta,k}$ and advantages computed by standardizing terminal
returns across the full rollout batch. The current and reference policies share the
same variance in each channel. We clip the global gradient norm before each AdamW
update and skip the update if the batch-mean reference displacement exceeds $\kappa$.
We refresh the frozen reference policy every five iterations (Table~\ref{tab:rl-config}).
To reduce memory use, we compute gradients for 25 of the 50 transitions in each rollout,
stratified across time. We exclude the transition at $t=0$, where exploration variance
vanishes.

\textbf{Reference-penalty interpretation.}
In the fractional-coordinate channel, $\mu_{\theta,k}^{F}$ and $\mu_{\mathrm{ref},k}^{F}$
in Equation~\eqref{eq:reference-displacement} are pre-wrap Euler--Maruyama means evaluated
from the same state $F_k$, so their difference cancels the shared origin:
$\mu_{\theta,k}^{F}-\mu_{\mathrm{ref},k}^{F}=\Delta t_k[v_{\theta}^{F}(x_k,t_k)-v_{\mathrm{ref}}^{F}(x_k,t_k)]$.
Unit-cell boundary crossings therefore introduce no discontinuous jump; wrapping is
applied only after sampling the next state, while likelihoods use the nearest-image
residual of Equation~\eqref{eq:minimage-residual}. Equation~\eqref{eq:reference-displacement}
thus acts as a local regularizer on velocity-field drift rather than the exact KL
divergence between wrapped Gaussian transitions.

\subsection{Terminal reward design}
\label{app:rl-reward}

Let $e_i$ be the energy above hull in $\eV/\mathrm{atom}$ after in-loop NequIP relaxation
and let $f_i=\ind{e_i\text{ is finite}}$. We set $\bar e_i=e_i$ for successful evaluations
and $\bar e_i=3\,\eV/\mathrm{atom}$ for failures. Failed evaluations receive zero for all
indicator terms. Table~\ref{tab:rl-reward-components} lists the seven reward components.
The near-hull bonus includes stable structures, which also receive the stable bonus.
The benchmark counts stable and metastable structures separately (Equation~\eqref{eq:thresholds}).

\begin{table}[!htbp]
  \papertablesetup
  \caption{Terminal reward components and aggregation weights used in single-stage RL.}
  \label{tab:rl-reward-components}
  \renewcommand{\arraystretch}{1.15}
  \begin{tabularx}{\linewidth}{@{}lYr@{}}
    \toprule
    Component & Definition & Weight \\
    \midrule
    Dense energy ($r_i^{\mathrm{energy}}$) & $-\clip(\bar e_i,\,0,\,3)$ & $1.00$ \\
    Near-hull bonus ($r_i^{\mathrm{meta}}$) & $f_i\,\ind{e_i\le 0.1\,\eV/\mathrm{atom}}$ & $2.00$ \\
    Stable bonus ($r_i^{\mathrm{stable}}$) & $f_i\,\ind{e_i\le 0}$ & $1.00$ \\
    Chemical validity ($r_i^{\mathrm{valid}}$) & $f_i$ if the composition passes the SMACT
      charge and electronegativity checks \citep{davies2019smact}, zero otherwise & $1.00$ \\
    Creativity ($r_i^{\mathrm{creative}}$) & Composition novelty, batch uniqueness and
      structural distance (Eq.~\eqref{eq:reward-creativity}) & $1.50$ \\
    Composition diversity ($r_i^{\mathrm{compdiv}}$) & Normalized leave-one-out utility for
      element fractions (Eq.~\eqref{eq:reward-diversity}) & $1.00$ \\
    Structural diversity ($r_i^{\mathrm{structdiv}}$) & Normalized leave-one-out utility for
      standardized $\operatorname{AMD}_{100}$ (Eq.~\eqref{eq:reward-diversity}) & $0.25$ \\
    \bottomrule
  \end{tabularx}
\end{table}

\textbf{Creativity.}
The training-time creativity proxy combines composition novelty, within-batch uniqueness,
and a continuous structural distance. Let $q_i$ be the reduced composition of sample $i$ and
$n_i=\ind{q_i\notin\mathcal Q_{\mathrm{train}}}$ indicate novelty against a fixed training
reference set sampled once without replacement (seed 0). For an inexpensive uniqueness proxy,
we form $\operatorname{key}_i=(q_i,\operatorname{round}_{0.1\,\text{\AA}}(a_i,b_i,c_i))$ and
set $u_i=1$ if $\operatorname{key}_i$ has not appeared earlier in the current rollout batch
and $u_i=0$ otherwise.
Let $h_i=\operatorname{AMD}_{100}(x_i)\in\mathbb R^{100}$ be the Average Minimum Distance
descriptor from the first 100 periodic-neighbor distances. Among samples sharing reduced
composition $q_i$, let $\mathcal C_i=\{h_j:j\neq i,\,q_j=q_i\}\cup\mathcal H_{\mathrm{ref}}(q_i)$
and define the nearest Chebyshev distance
\begin{equation}
  d_i = \min_{h\in\mathcal C_i}\lVert h_i-h\rVert_\infty
  \qquad (\text{with } d_i=1 \text{ when } \mathcal C_i=\emptyset).
  \label{eq:creativity-distance}
\end{equation}
The creativity reward is
\begin{equation}
  r_i^{\mathrm{creative}}
  =
  f_i
  \begin{cases}
    1, & n_i=1\ \text{and}\ u_i=1,\\
    0, & n_i=0\ \text{and}\ u_i=0,\\
    \min\{d_i,1\}, & n_i\neq u_i\ \text{and}\ h_i\ \text{is defined},\\
    0, & n_i\neq u_i\ \text{and}\ h_i\ \text{is undefined}.
  \end{cases}
  \label{eq:reward-creativity}
\end{equation}

\textbf{Composition and structural diversity.}
Composition diversity uses 95-dimensional element-fraction vectors $g_i^{\mathrm{comp}}$,
while structural diversity uses $\operatorname{AMD}_{100}(x_i)$ standardized by the reference
mean and standard deviation ($g_i^{\mathrm{struct}}=(h_i-\mu_{\mathrm{AMD}})/(\sigma_{\mathrm{AMD}}+10^{-6})$).
Both feature spaces use the degree-two polynomial kernel $K(x,y)=(x^\top y+1)^2$. For a
generated feature multiset $G=\{g_i\}_{i=1}^{M}$ ($M=B=96$, substituting zero vectors when a
feature cannot be constructed) and fixed reference set $H=\{h_j\}_{j=1}^{N}$, the
generated-set-dependent part of the negative unbiased squared MMD is
\begin{equation}
  \mathcal D_{\mathrm{gen}}(G,H)
  =
  -\frac{1}{M(M-1)}\sum_{i\neq j}K(g_i,g_j)
  +\frac{2}{MN}\sum_{i=1}^{M}\sum_{p=1}^{N}K(g_i,h_p)
  \qquad (M\ge 2,\ N\ge 1; \text{ else } 0).
  \label{eq:negative-mmd}
\end{equation}
Each sample's raw leave-one-out utility is
$\widehat r_i^{\mathrm{div}}=\mathcal D_{\mathrm{gen}}(G,H)-\mathcal D_{\mathrm{gen}}(G\setminus\{g_i\},H)$.
Over the valid normalization set $\mathcal V_{\mathrm{comp}}=\mathcal V=\{i:f_i=1\}$ (and
$\mathcal V_{\mathrm{struct}}=\{i\in\mathcal V:h_i\text{ is defined}\}$), we min--max normalize
each component $t\in\{\mathrm{comp},\mathrm{struct}\}$ to $[0,1]$ using
\begin{equation}
  r_i^{t\mathrm{div}}
  =
  f_i
  \frac{\widehat r_i^{t\mathrm{div}}-\min_{m\in\mathcal V_t}\widehat r_m^{t\mathrm{div}}}
       {\max_{m\in\mathcal V_t}\widehat r_m^{t\mathrm{div}}-\min_{m\in\mathcal V_t}\widehat r_m^{t\mathrm{div}}}.
  \label{eq:reward-diversity}
\end{equation}
We set $r_i^{t\mathrm{div}}=0$ if the required feature or reference set is unavailable,
if $|\mathcal V_t|<2$, or if the denominator is below $10^{-12}$.

\textbf{Standardization and failure handling.}
Each active component $j$ is standardized over finite-energy trajectories $\mathcal V=\{i:f_i=1\}$
as $z_i^j=(r_i^j-\mu_j)/(s_j+10^{-6})$ using population mean $\mu_j$ and standard deviation
$s_j$, then combined using the weights in Table~\ref{tab:rl-reward-components} to form
$\widetilde R_i$. A constant component over $\mathcal V$ contributes zero ranking signal. For
$|\mathcal V|\ge 2$, the final trajectory return assigns failed evaluations one unit below the
worst valid sample:
\begin{equation}
  R_i
  =
  \begin{cases}
    \widetilde R_i, & i\in\mathcal V,\\
    \displaystyle\min_{m\in\mathcal V}\widetilde R_m-1, & i\notin\mathcal V,
  \end{cases}
  \label{eq:failed-return}
\end{equation}
falling back to the unstandardized weighted sum if $|\mathcal V|<2$. Failed trajectories remain
in the batch for advantage normalization (Equation~\eqref{eq:rl-advantage}). All novelty, uniqueness, and diversity
quantities above are training-time proxies.

\subsection{Training schedule, terminal evaluation, and checkpoint selection}
\label{app:checkpoint-selection}

\textbf{Training schedule.} We initialize RL from the exponential moving average (EMA)
weights of the best QB-SFT checkpoint and train the policy with 50-step stochastic
rollouts. For checkpoint selection and final evaluation, we use the regular policy
with 150 deterministic Euler steps (Table~\ref{tab:rl-config}).

\begin{table}[!htbp]
  \papertablesetup
  \caption{Reported reinforcement-learning configuration on MP-20. Reward weights are
  listed in Table~\ref{tab:rl-reward-components}.}
  \label{tab:rl-config}
  \begin{tabular*}{\linewidth}{@{\extracolsep{\fill}}llll@{}}
    \toprule
    Parameter & Setting & Parameter & Setting \\
    \midrule
    Initialization
      & \begin{tabular}[t]{@{}l@{}}
          Best SFT checkpoint;\\
          EMA weights
        \end{tabular}
      & Learning rate
      & $8\times10^{-5}$ \\
    RL iterations
      & 40
      & Global gradient-norm bound
      & 2.0 \\
    Batch size
      & 96
      & Reference coefficient $\beta$
      & $5\times10^{-4}$ \\
    Rollout transitions
      & 50
      & Reference skip threshold $\kappa$
      & 5.0 \\
    Gradient transitions
      & 25, stratified
      & Reference refresh period
      & every 5 iterations \\
    Epochs per rollout
      & 1
      & Shallow / deep relaxation
      & 50 / 200 steps \\
    Exploration
      & $(0.15,\,0.15,\,0.15)$
      & Deep-relaxation cutoff
      & $0.15\,\eV/\mathrm{atom}$ \\
    Fractional residual
      & nearest periodic image
      & Energy sanitization floor
      & $-0.5\,\eV/\mathrm{atom}$ \\
    DNG evaluation steps
      & 150, deterministic
      & & \\
    \bottomrule
  \end{tabular*}
\end{table}

\textbf{Two-pass relaxation and terminal evaluation.}
The terminal evaluator first applies numerical and geometric checks before
calling the interatomic potential. A decoded structure is rejected if it
contains non-finite coordinates or lattice parameters, has
$V<10^{-3}\,\text{\AA}^3$ or $V/N<10^{-3}\,\text{\AA}^3$, has a smallest
lattice singular value below $10^{-3}\,\text{\AA}$, has lattice condition
number above $10^6$, has normalized Gram determinant below $10^{-8}$, or, for
$N\geq2$, has a minimum interatomic distance below $0.5\,\text{\AA}$.

Structures that pass these checks first undergo a 50-step NequIP relaxation
\citep{batzner2022nequip}. Candidates with a provisional
$E_{\mathrm{hull}}\le0.15\,\eV/\mathrm{atom}$ are then relaxed for 200 steps, and the
longer relaxation result replaces the initial one. If the second relaxation
fails, the earlier value is not restored. This two-pass procedure concentrates
the more expensive relaxation on structures close enough to the convex hull for
additional optimization to affect their ranking.

Post-relaxation structures with a minimum interatomic distance below
$0.5\,\text{\AA}$ are rejected. Energies below
$-0.5\,\eV/\mathrm{atom}$ are also treated as invalid, as such values indicate
pathological relaxation outcomes rather than physically meaningful structures.

\textbf{Checkpoint selection and final evaluation.}
We select RL checkpoints using a reduced internal evaluation and report final performance
through a separate, full-budget evaluation. Regular-policy checkpoints saved after iterations
10, 20, 30, and 40 are ranked by $\sun{}{+}\msun{}$, with ties resolved by higher $\msun{}$,
higher validity, and then the earlier iteration.

For checkpoint selection, we use 150 deterministic flow steps with coordinate anti-annealing
on a uniform grid ($a=4, s=0$) and sampling seed 21793. Each checkpoint
generates 2,500 structures, from which 650 are sampled uniformly without replacement using
the fixed seed and subjected to 200 steps of NequIP pre-relaxation. The fixed-seed procedure
then constructs a set of 625 successfully exported relaxed CIFs for MACE hull evaluation.
An evaluation is valid only if exactly 625 CIFs are available and at least 80\% of the
benchmark-valid structures receive finite MACE hull scores. All selection rates use the
fixed denominator of 625, including invalid or failed benchmark samples.

For Tables~\ref{tab:lemat} and~\ref{tab:lemat-alex}, we independently evaluate the
selected checkpoint under the full LeMat-GenBench protocol (Section~\ref{app:eval-budget})
and recompute all metrics from the generated structures.

\subsection{Reward-component ablations}
\label{app:reward-ablations}

We removed one reward component at a time while keeping the SFT initialization, RL schedule,
sampler and checkpoint selection fixed (Section~\ref{app:checkpoint-selection}).
Removing chemical validity, composition diversity or creativity reduced \msun{} by $4.44$,
$3.16$ and $4.32$ percentage points, respectively (Table~\ref{tab:external_reward_ablation}).
Even without the creativity term, novelty rose from $63.56\%$ for PT-SFT to $67.40\%$
after RL, and \msun{} rose from $33.96\%$ to $36.80\%$.

\begin{table}[H]
  \papertablesetup
  \caption{Removing chemical validity, composition diversity or creativity reduces
  \msun{} on MP-20 by $3.16$--$4.44$ percentage points.}
  \label{tab:external_reward_ablation}
  \setlength{\tabcolsep}{2.5pt}
  \begin{tabular*}{\linewidth}{@{\extracolsep{\fill}}l*{10}{c}@{}}
    \toprule
    \dngheader{Configuration}
    \midrule
    PT--SFT
    & 97.40 & 97.20 & 63.56 & 9.00 & 57.00 & 1.88 & 33.96 & 0.0873 & $-0.9074$ & 0.0911 \\
    RL w/o chemical validity
    & 97.64 & 96.20 & 66.60 & 9.44 & 57.56 & 2.04 & 36.68 & 0.0830 & $-0.9099$ & 0.0953 \\
    RL w/o composition diversity
    & 97.24 & 95.80 & 73.76 & 8.40 & 54.00 & 2.92 & 37.96 & 0.0923 & $-0.8478$ & 0.1051 \\
    RL w/o creativity
    & 97.40 & 95.32 & 67.40 & 9.16 & 56.04 & 1.92 & 36.80 & 0.0875 & $-0.9543$ & 0.0855 \\
    \textbf{Full RL}
    & \textbf{97.68} & 96.72 & \textbf{75.48} & 7.08 & 57.32 & 2.72 & \textbf{41.12} & 0.0872 & $-0.8972$ & 0.1087 \\
    \bottomrule
  \end{tabular*}
\end{table}

\section{Inference-time sampling optimization}
\label{app:sampling-optimization}

\begin{figure}[H]
  \centering
  \includegraphics[width=\linewidth]{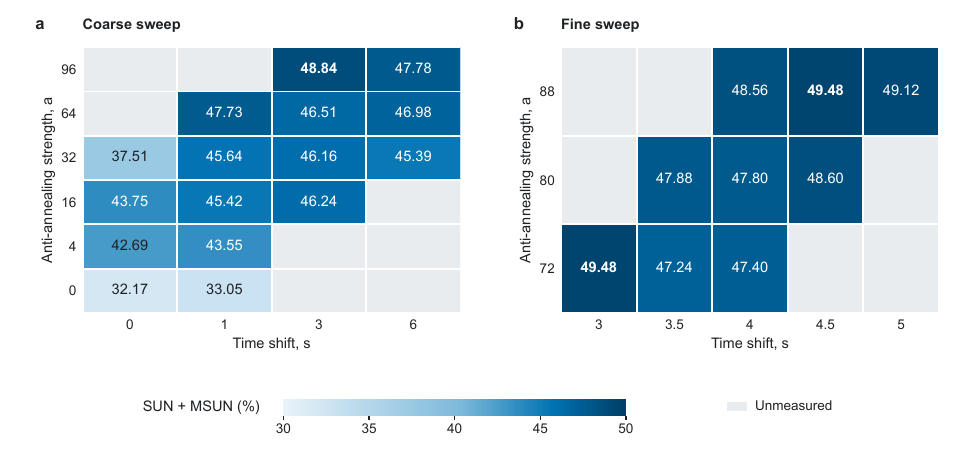}
  \caption{Joint inference-time optimization of anti-annealing ($a$) and time shift ($s$)
  raises MP-20 PT-SFT-RL combined yield to $49.48\%$.
  \textbf{a}, Coarse sweep. \textbf{b}, Fine sweep on the same colour scale.
  Each cell gives the percentage of unique, novel structures with
  $E_{\mathrm{hull}}\leq 0.1\,\eV/\mathrm{atom}$ (\sun{}+\msun{}).
  Bold values mark the maxima. Grey cells indicate unmeasured settings.}
  \label{fig:sampling-sweep-mp20}
\end{figure}

With the MP-20 PT-SFT-RL checkpoint fixed, we jointly varied the coordinate
anti-annealing strength $a$ and time shift $s$ in Equation~\eqref{eq:aa}
across two sampling sweeps (Figure~\ref{fig:sampling-sweep-mp20}).
Among the 16 coarse settings, $(a,s)=(96,3)$ gave the highest combined
\sun{}+\msun{} yield ($48.84\%$, Figure~\ref{fig:sampling-sweep-mp20}a).
The fine sweep evaluated nine combinations with $72\leq a\leq 88$ and
$3\leq s\leq 5$. Two settings, $(72,3)$ and $(88,4.5)$, tied at $49.48\%$.
Table~\ref{tab:lemat} reports the latter setting, with $2.92\%$ \sun{} and $46.56\%$
\msun{}. This observed sweep maximum is $5.64$ percentage points above the $43.84\%$
obtained with the same model at $a=4, s=0$.

\section{Robustness and distributional analysis}
\label{app:additional}

\subsection{Stability distributions and cross-MLIP consistency}
\label{app:stability-dist}

\begin{figure}[H]
    \centering
    \includegraphics[width=\linewidth]{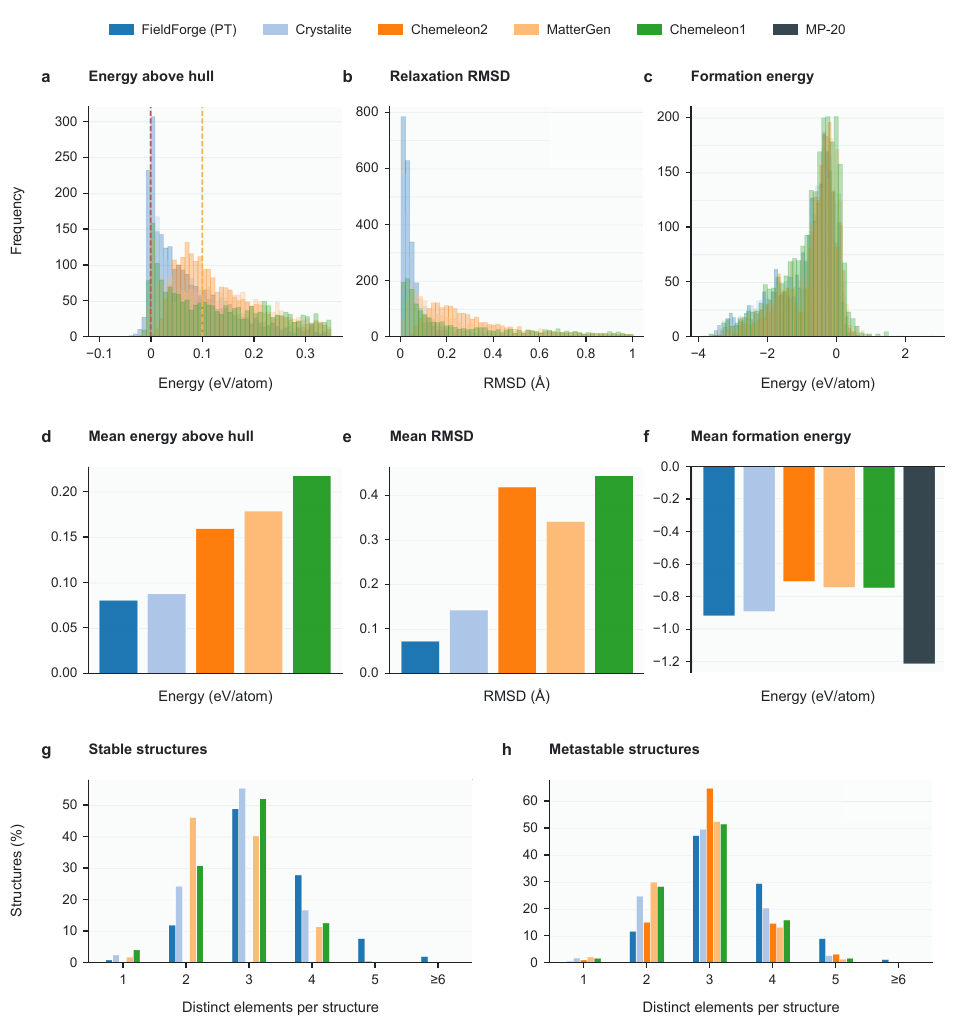}
    \caption{\model{} (PT) achieves lower $E_{\mathrm{hull}}$, smaller relaxation
    displacements, and higher multicomponent diversity than competing generators.
    \textbf{a--c}, Distributions of $E_{\mathrm{hull}}$, relaxation RMSD and formation
    energy per atom under the LeMat-GenBench protocol. Dashed lines in \textbf{a}
    mark $0$ and $0.1\,\eV/\mathrm{atom}$.
    \textbf{d--f}, Corresponding means in legend order, with MP-20 as a reference in
    \textbf{f} only. \textbf{g,h}, Number of distinct elements per structure in the
    stable and metastable subsets, respectively.}
    \label{fig:stability_comparisons}
\end{figure}

Relative to the compared generators, \model{} (PT) shifts the generated distribution toward
lower $E_{\mathrm{hull}}$, more negative formation energies, and smaller relaxation RMSD
(Figure~\ref{fig:stability_comparisons}a--f), indicating that its structures already lie
closer to relaxed local minima. Its stable and metastable subsets also contain a larger share
of multicomponent crystals with four or more distinct elements
(Figure~\ref{fig:stability_comparisons}g,h), showing that these energetic gains are not
achieved by collapsing onto chemically simple compositions.

\begin{figure}[H]
    \centering
    \includegraphics[width=\linewidth]{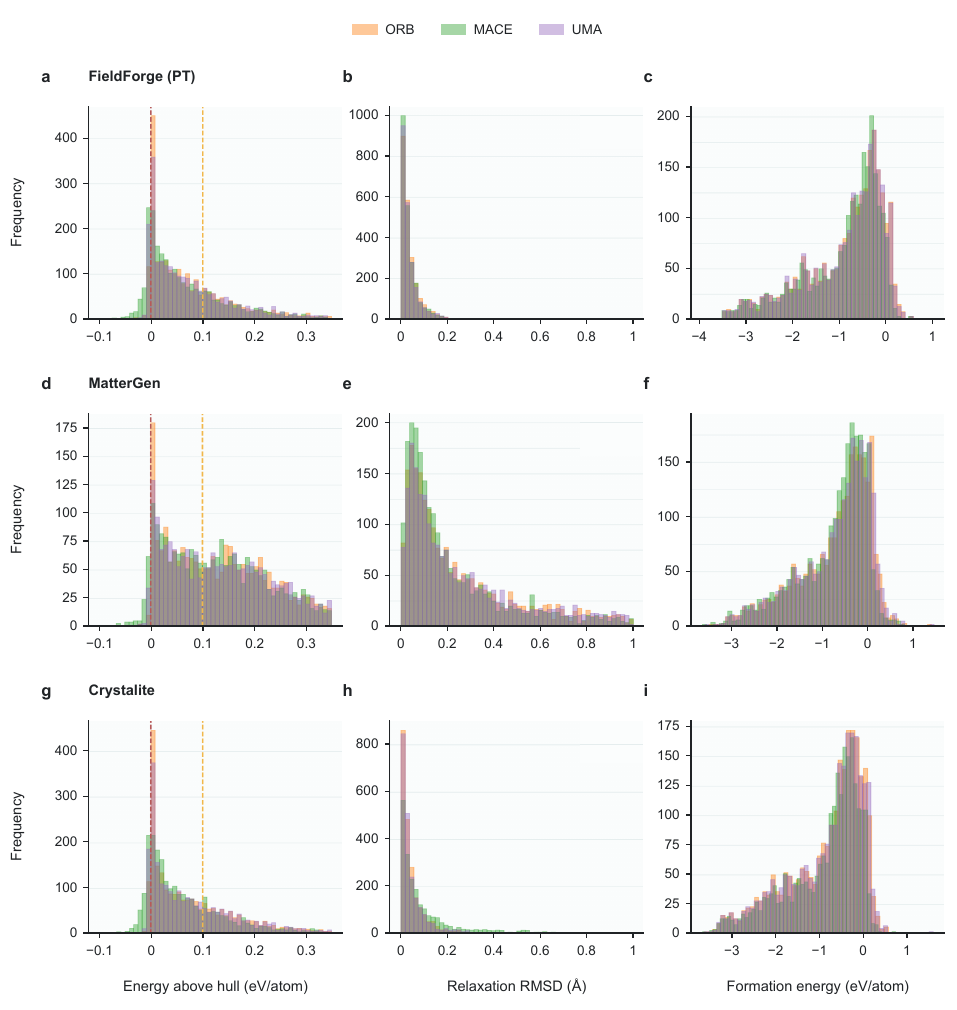}
    \caption{Low-$E_{\mathrm{hull}}$ and small-RMSD stability profiles of \model{} (PT)
    persist across ORB, MACE, and UMA.
    \textbf{a--c}, \model{} (PT). \textbf{d--f}, MatterGen. \textbf{g--i}, Crystalite.
    Columns show energy above hull, relaxation RMSD and formation energy per atom.
    Colours distinguish ORB, MACE and UMA, each using its own LeMat-GenBench relaxation,
    reference hull and formation-energy protocol. Dashed lines mark the stability thresholds.}
    \label{fig:3mlips_stability_comparisons}
\end{figure}

These distributional advantages persist across all three MLIP back-ends---MACE, UMA, and ORB
\citep{batatia2025foundationmodelatomisticmaterials,wood2025umafamilyuniversalmodels,rhodes2025orbv3atomisticsimulationscale}
(Figure~\ref{fig:3mlips_stability_comparisons}). Although fine-grained distribution shapes
vary slightly by potential, \model{} (PT) consistently concentrates at lower $E_{\mathrm{hull}}$
and smaller relaxation displacements under every evaluator, confirming that its stability
gains are not specific to a single potential.

\subsection{Crystallographic symmetry and elemental distributions}
\label{app:sym-elem}

\begin{figure}[H]
    \centering
    \includegraphics[width=\linewidth]{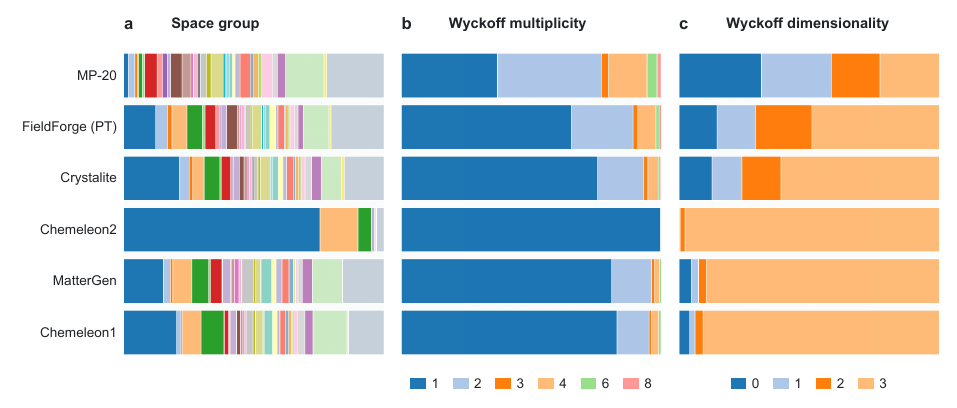}
    \caption{\model{} (PT) retains broad space-group and Wyckoff coverage without
    explicit symmetry constraints.
    \textbf{a}, Space group. \textbf{b}, Wyckoff multiplicity.
    \textbf{c}, Wyckoff dimensionality. MP-20 is the reference. We use relaxed
    structures for FieldForge (PT) and Crystalite and as-generated structures for
    MatterGen, Chemeleon1 and Chemeleon2. Assignments use pymatgen's
    \texttt{SpaceGroupAnalyzer} with a distance tolerance of \qty{0.1}{\angstrom}.
    Chemeleon without a suffix denotes Chemeleon1 throughout this supplement.}
    \label{fig:symmetry_comparisons}
\end{figure}

Although \model{} (PT) imposes no explicit crystallographic symmetry constraints, its
generated crystals retain broad coverage across space groups, Wyckoff multiplicities, and
Wyckoff dimensionalities rather than collapsing onto a narrow structural class
(Figure~\ref{fig:symmetry_comparisons}).

\begin{figure}[H]
    \centering
    \includegraphics[width=\linewidth]{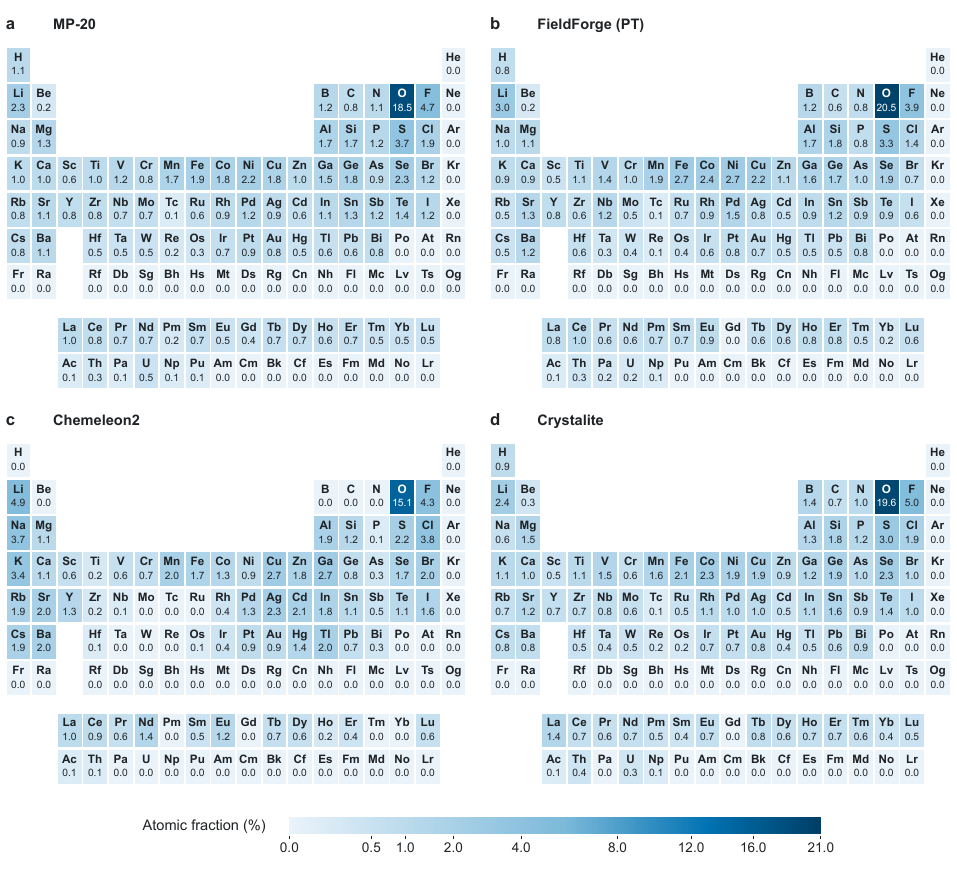}
    \caption{Compared with MP-20 and Crystalite, \model{} (PT) shows higher
    atomic fractions of Co, Ni and Cu and a lower fraction of Te.
    \textbf{a}, MP-20 reference. \textbf{b}, \model{} (PT), relaxed.
    \textbf{c}, Chemeleon2, unrelaxed. \textbf{d}, Crystalite, relaxed.
    Percentages are based on pooled atom counts across valid structures.
    All panels share a square-root colour scale.}
    \label{fig:element_distribution_comparisons}
\end{figure}

At the elemental level, \model{} (PT) does not merely mirror MP-20 frequencies: it places
higher atomic fractions on transition metals such as Co, Ni, and Cu and lower weight on Te
relative to both MP-20 and Crystalite (Figure~\ref{fig:element_distribution_comparisons}),
reflecting distinct chemical-space exploration across generators.

\filbreak
\subsection{Sensitivity to the pre-relaxation potential at evaluation time}
\label{app:eval-prerelax}

We varied only the potential used to pre-relax the generated structures before
LeMat-GenBench evaluation. Replacing NequIP with MACE, Orb-v3 or UMA reduces
\msun{} by at most $0.88$ percentage points, with little variation in novelty
(Table~\ref{tab:rl_prerelax_robustness}).

\begin{table}[H]
  \papertablesetup
  \caption{Effect of the pre-relaxation potential on MP-20. All rows use the same
  structures from a single PT-SFT-RL checkpoint.}
  \label{tab:rl_prerelax_robustness}
  \begin{tabular*}{\linewidth}{@{\extracolsep{\fill}}l*{10}{c}@{}}
    \toprule
    \dngheader{Pre-relaxation}
    \midrule
    NequIP (original) & 97.68 & 96.72 & 75.48 & 7.08 & 57.32 & 2.72 & 41.12 & 0.0872 & $-0.8972$ & 0.1087 \\
    MACE              & 97.64 & 95.84 & 75.60 & 6.64 & 57.08 & 2.56 & 40.56 & 0.0891 & $-0.8954$ & 0.1252 \\
    Orb-v3            & 97.64 & 95.92 & 75.92 & 7.04 & 56.20 & 2.64 & 40.28 & 0.0887 & $-0.8958$ & 0.1046 \\
    UMA               & 97.64 & 95.86 & 75.33 & 6.89 & 56.72 & 2.60 & 40.24 & 0.0894 & $-0.8955$ & 0.1137 \\
    \bottomrule
  \end{tabular*}
\end{table}

\subsection{Compositional diversity and robustness audit}
\label{app:composition_audit}

\begin{figure}[!htbp]
    \centering
    \includegraphics[width=\linewidth]{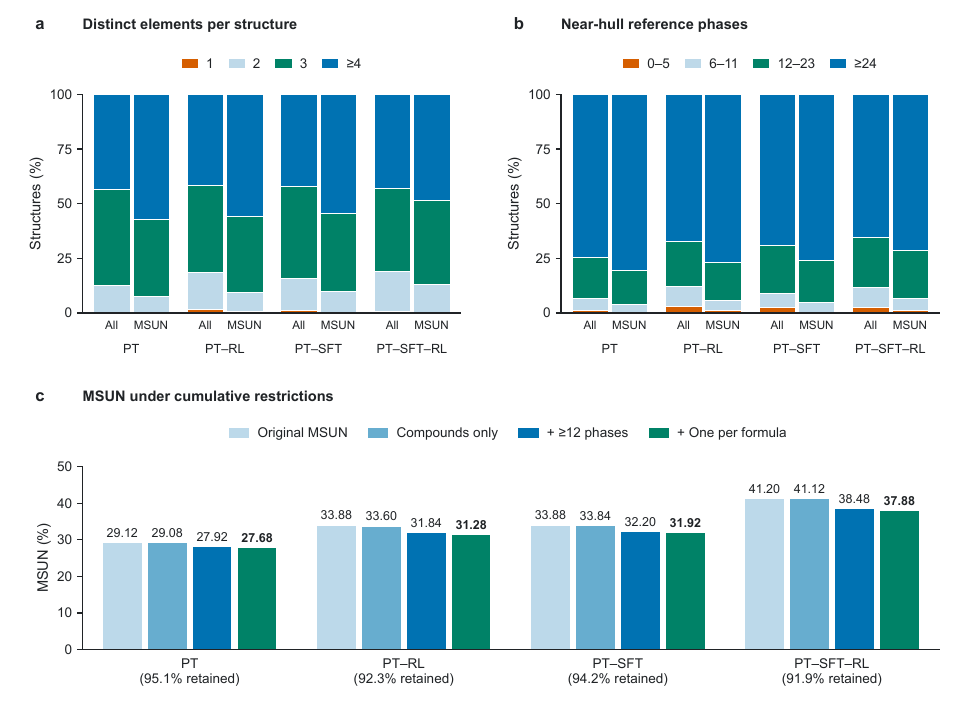}
    \caption{PT-SFT-RL preserves compositional diversity and retains $91.9\%$ of its
    \msun{} yield under cumulative compositional restrictions (separate audit run).
    \textbf{a,b}, Number of distinct elements and near-hull reference phases per
    structure, respectively, for all generated structures and the \msun{} subset.
    \textbf{c}, \msun{} after cumulative restrictions, using the original sample
    count at each stage as the denominator. Percentages below the bars give the fraction of
    the original \msun{} yield retained after all three restrictions.}
    \label{fig:composition_audit}
\end{figure}

We audited all four training stages in a separate run.
Both the full sets and the \msun{} subsets retain a broad range of element counts and
near-hull reference-phase counts after RL (Figure~\ref{fig:composition_audit}a,b).
We then excluded single-element structures, required at least 12 near-hull reference
phases and retained at most one candidate per formula. After all three restrictions,
PT--SFT--RL retains $91.9\%$ of its original \msun{} yield and exceeds PT--SFT by
$5.96$ percentage points ($37.88\%$ versus $31.92\%$, Figure~\ref{fig:composition_audit}c).

\begin{figure}[!htbp]
    \centering
    \includegraphics[width=\linewidth]{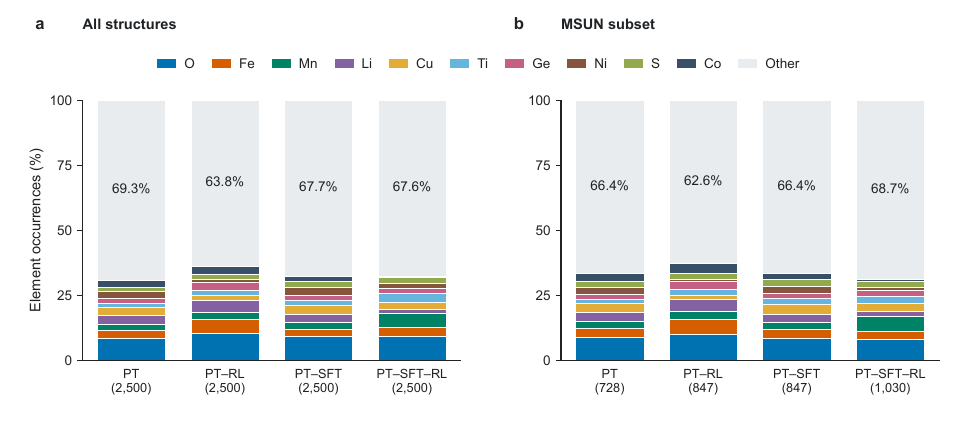}
    \caption{Broad elemental coverage persists after PT-SFT-RL, with over two-thirds
    of occurrences outside the ten named elements.
    \textbf{a}, All generated structures. \textbf{b}, Structures qualifying for \msun{}.
    The grey segment gives the share of occurrences outside the ten named elements.
    Counts below bars indicate the number of structures in each set.}
    \label{fig:element_occurrence_audit}
\end{figure}

The ten elements highlighted in Figure~\ref{fig:element_occurrence_audit} account for
less than a third of element occurrences after PT--SFT--RL. The remaining elements
account for $67.6\%$ of occurrences in the full set and $68.7\%$ in the \msun{} subset.

\clearpage
\section{Materials rediscovery and discovery}
\label{app:discovery}

\subsection{Rediscovery of ICSD-linked structures}
\label{app:phase-rediscovery}

We compared crystals generated by \model{} with the MP-20 dataset (45,229 entries) and the
Materials Project database (snapshot v2026.09.28) using pymatgen's StructureMatcher
\citep{ong2013pymatgen} on structures sharing the same reduced composition, with
primitive-cell reduction and volume scaling enabled ($\mathrm{ltol} = 0.2$,
$\mathrm{stol} = 0.3$, and $\mathrm{angle\_tol} = 5^{\circ}$), accepting matches in either
direction. For each generated structure matching an ICSD-linked Materials Project entry,
we checked both structures against MP-20 and retained the pair only if neither matched
any MP-20 entry; this screens rediscovery outside MP-20 separately from the benchmark
novelty test in Section~\ref{app:eval-dng}.

We identified 55 distinct Materials Project entries with a generated counterpart
(Table~\ref{tab:phase-rediscovery}). We count each Materials Project identifier once,
including when it links to multiple ICSD records. The Materials Project snapshot flags
nine of these entries as theoretical. We retain these flags to distinguish database
links from direct evidence of experimental characterization. The first six rows give
the reference structures shown in Figure~\ref{fig:phase-rediscovery}.

\begingroup
\small
\setlength{\tabcolsep}{3pt}
\setlength{\LTcapwidth}{\linewidth}
\setlength{\LTleft}{0pt}
\setlength{\LTright}{0pt}
\begin{longtable}{@{\extracolsep{\fill}}llcr>{\raggedright\arraybackslash}p{0.525\linewidth}@{}}
  \caption{Generated structures matching 55 ICSD-linked Materials Project entries absent from MP-20.
    Each row corresponds to a Materials Project entry and its representative generated
    counterpart. Space groups are those of the Materials Project reference structures.
    The dimensionless root-mean-square displacement (RMSD) quantifies the atomic site
    displacements after structural matching and volume scaling, normalized by the cube
    root of the average volume per site. All associated ICSD record numbers are listed.
    $\dagger$ denotes entries classified as theoretical in the Materials Project snapshot.}
  \label{tab:phase-rediscovery} \\
  \toprule
  Phase & MP ID & Space group & RMSD & ICSD records \\
  \midrule
  \endfirsthead
  \multicolumn{5}{@{}l@{}}{\textit{Table~\thetable\ continued}} \\
  \toprule
  Phase & MP ID & Space group & RMSD & ICSD records \\
  \midrule
  \endhead
  \bottomrule
  \endfoot
  $\mathrm{NbN}$ & mp-1580 & $Fm\bar{3}m$ & $0.0000$ & 982, 26951, 41586, 76263, 167803, 167852, 183183, 183423, 185549, 236420, 236421, 604392, 644537, 644539, 644545, 644547, 644550, 644551, 644552, 644554, 644557, 644561 \\
  $\mathrm{VC}$ & mp-1282 & $Fm\bar{3}m$ & $0.0000$ & 22263, 26953, 77563, 159870, 181051, 619049, 619054, 619055, 619056, 619057, 619061, 619065, 619066, 619067, 619071, 619074, 619075, 619077, 619079 \\
  $\mathrm{Ca_{2}MnO_{4}}$ & mp-1205312 & $I4/mmm$ & $0.0032$ & 74346, 74347 \\
  $\mathrm{NiS}$ & mp-594 & $P6_{3}/mmc$ & $0.0000$ & 29313, 49665, 151603, 151604, 166473, 602488, 603606, 646334, 646338, 646340, 646345, 646348, 646352, 646355 \\
  $\mathrm{LaMnO_{3}}$ & mp-17554 & $Pnma$ & $0.0069$ & 16280, 16281, 50334, 50335, 50336, 51653, 56616, 82226, 82227, 82228, 83761, 88388, 90424, 91175, 161928, 161929, 162002, 167070, 168694, 182575, 182576, 185279 \\
  $\mathrm{Ca_{2}CrSbO_{6}}$ & mp-1189906 & $P2_{1}/c$ & $0.0117$ & 290790 \\
  $\mathrm{Sr_{2}FeReO_{6}}$ & mp-552162 & $I4/m$ & $0.0706$ & 150702 \\
  $\mathrm{VN}$ & mp-925 & $Fm\bar{3}m$ & $0.0000$ & 22321, 26949, 62468, 76526, 76950, 152808, 155292, 167800, 169819, 183421, 188216, 236419, 236803, 236804, 604393, 644847, 644849, 644850, 644852, 644853, 644854, 644855, 644856, 644857, 644858, 644859, 644862, 644863 \\
  $\mathrm{PbCrO_{3}}$ & mp-22364 & $Pm\bar{3}m$ & $0.1251$ & 160196, 194155 \\
  $\mathrm{Sr_{2}NiReO_{6}}$ & mp-22353 & $I4/m$ & $0.0532$ & 173487, 173490 \\
  $\mathrm{PrO_{2}}$ & mp-1302 & $Fm\bar{3}m$ & $0.0049$ & 28786, 53996, 77653, 105541, 182201, 647292, 647300, 647303, 647305 \\
  $\mathrm{Cu_{4}V_{4}O_{12}}$ & mp-1105167 & $Im\bar{3}$ & $0.0684$ & 195438, 195439 \\
  $\mathrm{Nd_{2}Fe_{17}}$ & mp-1510 & $R\bar{3}m$ & $0.0022$ & 103550, 106661, 107530, 154498, 154709, 164326, 164327, 164356, 190226, 190229, 190243, 190272, 190292, 190293, 190294, 190295, 190296, 603436, 632837, 632839, 632843, 632844, 632847, 632850, 632851, 632852, 632854, 656347, 656480, 657082, 657210, 658446 \\
  $\mathrm{YCu_{3}Mn_{4}O_{12}}$ & mp-504836 & $Im\bar{3}$ & $0.0109$ & 38418, 38419 \\
  $\mathrm{AgNbO_{3}}$ & mp-12725 & $Pm\bar{3}m$ & $0.0521$ & 55649 \\
  $\mathrm{TiS_{2}}$ & mp-1072088\textsuperscript{$\dagger$} & $Pnnm$ & $0.0127$ & 181502 \\
  $\mathrm{LaMnO_{3}}$ & mp-19157 & $C2/c$ & $0.0654$ & 150258 \\
  $\mathrm{LaMnO_{3}}$ & mp-19168 & $R\bar{3}c$ & $0.0781$ & 55953, 55965, 55966, 55967, 55968, 55969, 55970, 55971, 55972, 55973, 80370, 90355, 96038, 154049, 155545, 161927, 162001, 164470, 167061, 167062, 167063, 167064, 167065, 167066, 167067, 167068, 167069, 180179, 188402 \\
  $\mathrm{K_{3}MnO_{4}}$ & mp-19140 & $I\bar{4}2m$ & $0.1003$ & 108935 \\
  $\mathrm{Li_{2}VGeO_{5}}$ & mp-18809 & $P4/nmm$ & $0.0024$ & 86777 \\
  $\mathrm{LiCrGe_{2}O_{6}}$ & mp-1105411 & $C2/c$ & $0.0278$ & 174432, 194812, 194813 \\
  $\mathrm{Sr_{2}FeO_{3}}$ & mp-1071505 & $Immm$ & $0.0052$ & 251018, 251019, 251020 \\
  $\mathrm{CaLaMn_{2}O_{6}}$ & mp-39689\textsuperscript{$\dagger$} & $Pmn2_{1}$ & $0.0027$ & 246478 \\
  $\mathrm{Sr_{2}ZrCoO_{6}}$ & mp-1079027\textsuperscript{$\dagger$} & $Fm\bar{3}m$ & $0.0575$ & 191363 \\
  $\mathrm{Cs_{2}CrF_{6}}$ & mp-557324 & $Fm\bar{3}m$ & $0.0075$ & 29007 \\
  $\mathrm{Cs_{2}KCrF_{6}}$ & mp-560956 & $Fm\bar{3}m$ & $0.0007$ & 9705 \\
  $\mathrm{Lu_{2}O_{3}}$ & mp-13068\textsuperscript{$\dagger$} & $P\bar{3}m1$ & $0.0012$ & 160217 \\
  $\mathrm{PtO}$ & mp-7947 & $P4_{2}/mmc$ & $0.0000$ & 26599, 164290 \\
  $\mathrm{CsSmCl_{3}}$ & mp-567939 & $Pm\bar{3}m$ & $0.0000$ & 31462 \\
  $\mathrm{Eu_{2}S_{3}}$ & mp-1106110 & $Pnma$ & $0.0215$ & 631610 \\
  $\mathrm{MnB_{2}}$ & mp-585 & $P6/mmm$ & $0.0000$ & 43664, 44445, 187733, 614731 \\
  $\mathrm{SmB_{2}}$ & mp-10141 & $P6/mmm$ & $0.0000$ & 44587, 615459 \\
  $\mathrm{TmBPd_{3}}$ & mp-10134 & $Pm\bar{3}m$ & $0.0040$ & 44546 \\
  $\mathrm{Nb_{5}Si_{3}}$ & mp-567871 & $P6_{3}/mcm$ & $0.0009$ & 645424, 645428 \\
  $\mathrm{MnN}$ & mp-6933 & $Fm\bar{3}m$ & $0.0000$ & 106932, 236807, 236808 \\
  $\mathrm{Ni_{3}SnN}$ & mp-1017632\textsuperscript{$\dagger$} & $Pm\bar{3}m$ & $0.0045$ & 183371 \\
  $\mathrm{SrN}$ & mp-1058586 & $Fm\bar{3}m$ & $0.0000$ & 158968 \\
  $\mathrm{SrN}$ & mp-1078609 & $Pnma$ & $0.0000$ & 410656 \\
  $\mathrm{HoMn_{2}}$ & mp-2769 & $Fd\bar{3}m$ & $0.0000$ & 104420, 104421, 164282, 180149, 180150, 180151, 180152, 180153, 180154, 180155, 180156, 180157, 180158, 180159, 180160, 180161, 180162, 180163, 180164, 180165, 180166, 180167, 180168, 180169, 180170, 180171, 180172, 180173, 180174, 639390, 639391, 639394, 639395, 639399, 639402, 656992 \\
  $\mathrm{ErMn_{2}}$ & mp-571090 & $Fd\bar{3}m$ & $0.0000$ & 106832 \\
  $\mathrm{BaMn_{2}Sn_{2}}$ & mp-22679 & $I4/mmm$ & $0.0045$ & 405, 58661 \\
  $\mathrm{EuMn_{2}Ge_{2}}$ & mp-672298 & $I4/mmm$ & $0.0018$ & 631295 \\
  $\mathrm{CeIr_{2}Sn_{2}}$ & mp-21358 & $P4/nmm$ & $0.0046$ & 106407, 621436 \\
  $\mathrm{U_{2}Ni_{2}In}$ & mp-647194 & $P4/mbm$ & $0.0021$ & 106863, 246629 \\
  $\mathrm{Zr_{5}Al_{3}}$ & mp-2044 & $P6_{3}/mcm$ & $0.0737$ & 58235, 167477, 609693, 609696, 609718, 609727 \\
  $\mathrm{ZrPt}$ & mp-11554 & $Pm\bar{3}m$ & $0.0000$ & 105857 \\
  $\mathrm{AuAl}$ & mp-10871 & $Pm\bar{3}m$ & $0.0000$ & 57495 \\
  $\mathrm{ZrRu_{3}}$ & mp-1017544\textsuperscript{$\dagger$} & $Pm\bar{3}m$ & $0.0000$ & 185641 \\
  $\mathrm{NbNi_{3}}$ & mp-999188\textsuperscript{$\dagger$} & $Pm\bar{3}m$ & $0.0000$ & 188229 \\
  $\mathrm{MgNi_{3}}$ & mp-1063661 & $Pm\bar{3}m$ & $0.0000$ & 193569 \\
  $\mathrm{Co_{3}Al}$ & mp-1018101\textsuperscript{$\dagger$} & $Pm\bar{3}m$ & $0.0000$ & 187962, 187986 \\
  $\mathrm{Fe_{2}VSn}$ & mp-636359 & $Fm\bar{3}m$ & $0.0000$ & 103644 \\
  $\mathrm{LaPt_{2}Si_{2}}$ & mp-4176 & $I4/mmm$ & $0.0019$ & 44700, 641712 \\
  $\mathrm{Pd_{3}PbC}$ & mp-21031 & $Pm\bar{3}m$ & $0.0000$ & 108178 \\
  $\mathrm{Os}$ & mp-8643\textsuperscript{$\dagger$} & $Fm\bar{3}m$ & $0.0000$ & 41523, 181103, 181137 \\
\end{longtable}
\endgroup

\clearpage
\subsection{Functional candidate screening and property calculations}
\label{app:candidate-properties}

\begin{figure}[H]
  \centering
  \includegraphics[width=0.7\linewidth]{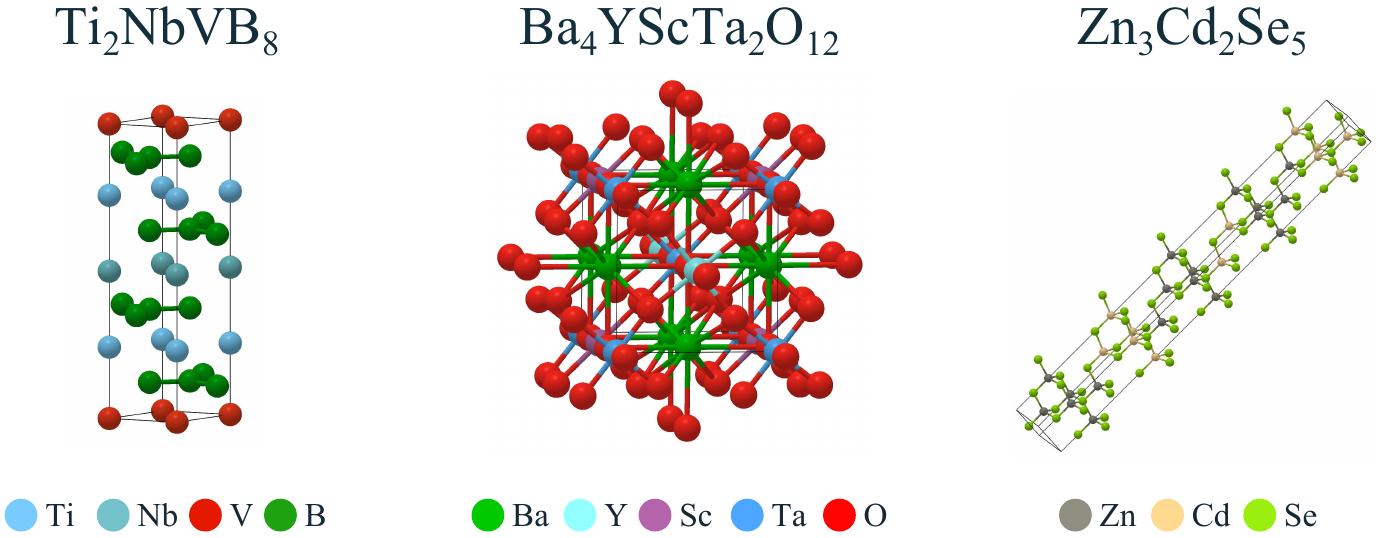}
  \caption{Three metastable candidates generated by \model{}. From left to right,
    $\mathrm{Ti_2NbVB_8}$, $\mathrm{Ba_4YScTa_2O_{12}}$ and $\mathrm{Zn_3Cd_2Se_5}$
    are predicted to exhibit high hardness, high static permittivity and high
    electron mobility, respectively.}
  \label{fig:candidate-structures}
\end{figure}

We screened generated structures that met the \sun{} or \msun{} criteria
(Section~\ref{app:eval-dng}; novelty assessed against the LeMat-GenBench reference corpus)
for mechanical, dielectric, and electronic transport properties. Table~\ref{tab:candidate-properties}
and Figure~\ref{fig:candidate-structures} summarize one representative candidate for each
property class.

\textbf{Stability screening.} We used LeMat-GenBench estimates of energy above hull
\citep{betala2025lematgenbench} and the HyFF machine-learning potential for phonon
frequencies \citep{wang2026hyff}. The three hull energies range from $7.54$ to
$24.15\,\mathrm{meV/atom}$, placing all three candidates in the metastable class and
within $25\,\mathrm{meV/atom}$ of the hull. The lowest phonon frequency is
$-0.028\,\mathrm{THz}$ for $\mathrm{Zn_3Cd_2Se_5}$, a small imaginary mode that warrants
further testing before assigning dynamical stability.

\textbf{Mechanical hardness.} For $\mathrm{Ti_2NbVB_8}$, we used the bulk modulus $B$ and
shear modulus $G$ from density functional theory (DFT) in the empirical model of
\citet{chen2011hardness}. With both moduli expressed in GPa and $k=G/B$, the model gives
the Vickers hardness in GPa as $H_{\mathrm V}=2(k^2G)^{0.585}-3$.

\textbf{Dielectric response.} For $\mathrm{Ba_4YScTa_2O_{12}}$, we calculated the static
relative permittivity using density functional perturbation theory (DFPT). We report
the electronic band gap calculated with the Perdew--Burke--Ernzerhof (PBE) functional
alongside this dimensionless dielectric response.

\textbf{Electron transport.} For $\mathrm{Zn_3Cd_2Se_5}$, we used DFT inputs in AMSET
\citep{ganose2021amset} to estimate the direction-averaged electron mobility at
$300\,\mathrm{K}$ and an electron concentration of $10^{17}\,\mathrm{cm^{-3}}$.
Figure~\ref{fig:candidate-structures} shows the three structures in table order.

\begin{table}[!htbp]
  \papertablesetup
  \caption{Calculated properties of three \model{} candidates. LeMat-GenBench provides
  $E_{\mathrm{hull}}$ and HyFF provides the minimum phonon frequency $\omega_{\min}$.}
  \label{tab:candidate-properties}
  \renewcommand{\arraystretch}{1.12}
  \begin{tabularx}{\linewidth}{@{}llYrr@{}}
    \toprule
    Candidate & Space group & Calculated property & $E_{\mathrm{hull}}$ & $\omega_{\min}$ \\
    & & & (meV/atom) & (THz) \\
    \midrule
    $\mathrm{Ti_2NbVB_8}$ & $P6/mmm$ & Vickers hardness $41.23\,\mathrm{GPa}$ & 12.00 & $0.000$ \\
    \addlinespace[2pt]
    $\mathrm{Ba_4YScTa_2O_{12}}$ & $P4/m$ & Static relative permittivity $59.58$\newline
      PBE band gap $3.044\,\eV$ & 7.54 & $0.000$ \\
    \addlinespace[2pt]
    $\mathrm{Zn_3Cd_2Se_5}$ & $R3m$ & Electron mobility\newline
      $962.69\,\mathrm{cm^2\,V^{-1}\,s^{-1}}$ & 24.15 & $-0.028$ \\
    \bottomrule
  \end{tabularx}
\end{table}

\clearpage
\section{Pretraining cost and comparison with other crystal generators}
\label{app:compute}

\textbf{FieldForge pretraining.}
We timed two runs of the same 67.54M-parameter architecture over 2.5 million steps
with a global batch size of 128. The original implementation split each batch across
two GPUs. The single-GPU implementation used block-wise compilation of the Transformer
and fused AdamW on an NVIDIA RTX PRO 5000 Blackwell with 72~GB of memory.
The run took 18~h 45~min 20~s, including periodic validation and generation evaluations.

\begin{table}[H]
  \papertablesetup
  \caption{Training costs for crystal generators. Panel~A reports two \model{} pretraining
  runs. Panel~B gives published costs under each study's own training protocol. We report elapsed hours and GPU-hours
  rounded independently.}
  \label{tab:compute}
  \vspace{0.6em}
  \renewcommand{\arraystretch}{1.18}
  \begin{tabular*}{\linewidth}{@{\extracolsep{\fill}}lrrrr@{}}
    \toprule
    \multicolumn{5}{@{}l}{\textbf{A. \model{} pretraining at a fixed step count}} \\
    \midrule
    Implementation & GPUs & Steps per second & Elapsed hours & GPU-hours \\
    \midrule
    Original        & 2 & 16.40 & 42.34 & 84.69 \\
    Optimized       & 1 & 37.03 & 18.76 & 18.76 \\
    \bottomrule
  \end{tabular*}

  \vspace{0.8em}
  \begin{tabular*}{\linewidth}{@{\extracolsep{\fill}}llllr@{}}
    \toprule
    \multicolumn{5}{@{}l}{\textbf{B. Training costs reported in the literature}} \\
    \midrule
    Model & Dataset & Hardware & Training scope & GPU-hours \\
    \midrule
    DiffCSP \citep{jiao2023diffcsp} & MP-20 & $1\times$ RTX 3090 & To convergence & 92.22 \\
    FlowMM \citep{miller2024flowmm} & MP-20 & $1\times$ RTX 3090 & To convergence & 106.37 \\
    CrysBFN \citep{wu2025periodic} & MP-20 & $1\times$ RTX 3090 & To convergence & 85.71 \\
    MCFlow-B \citep{seong2026mcflow} & MP-20 & $1\times$ RTX 3090 & Base model training & $\approx 48$ \\
    CrystalFormer \citep{cao2026reinforcement} & Alex-20 & $8\times$ A100 & Pretraining & $\approx 1{,}000$ \\
    \bottomrule
  \end{tabular*}
\end{table}

\textbf{Comparison within \model{}.}
The single-GPU run completed $2.26\times$ as many steps per second and used
$77.9\%$ fewer GPU-hours than the two-GPU run (Table~\ref{tab:compute}, panel~A).
Throughput per GPU increased by a factor of $4.52$.
Several settings changed together, so we cannot attribute the gain to any one
optimization. The timings measure the cost of a fixed number of steps. They do not
establish the time required to reach a given discovery yield.

\textbf{Comparison across studies.}
Wu et al.\ measured DiffCSP, FlowMM and CrysBFN on the same hardware
\citep[Table~4]{wu2025periodic}. Seong et al.\ report approximately two days
on one GPU for MCFlow-B on MP-20 \citep[Appendix~F]{seong2026mcflow}.
For CrystalFormer, Cao and Wang report approximately 1,000 GPU-hours for pretraining
on Alex-20 and a further 12--24 GPU-hours for reinforcement fine-tuning
\citep[Appendix~A]{cao2026reinforcement}. Table~\ref{tab:compute} excludes
post-training costs. Differences in GPU type, training data, stopping criteria
and evaluation schedules preclude direct speedup estimates across models.

\end{document}